%% file: main.tex
\documentclass{00_config/l4dc2027}

\input{00_config/packages}
\input{00_config/abbreviations}
\input{00_config/variables}
\makeatletter
\let\origmakecaption\@makecaption
\renewcommand{\@makecaption}[2]{\footnotesize\origmakecaption{#1}{#2}}
\makeatother

\title[How and Why to Train Your Control Barrier-Value Function]{How and Why to Train Your Control Barrier-Value Function}

\author{%
\Name{Manuel Hess\nametag{$^{1,2,*}$}}
\Email{manuel.hess@kit.edu}\\
\Name{Matthew Kim\nametag{$^{2,*}$}}
\Email{mak009@ucsd.edu}\\
\Name{Dylan Hirsch\nametag{$^{2}$}}
\Email{dhirsch@ucsd.edu}\\
\Name{Azra Begzadi\'c\nametag{$^{2}$}}
\Email{abegzadic@ucsd.edu}\\
\Name{Jorge Cort\'es\nametag{$^{2}$}}
\Email{cortes@ucsd.edu}\\
\Name{S\"oren Hohmann\nametag{$^{1}$}}
\Email{soeren.hohmann@kit.edu}\\
\Name{Sylvia Herbert\nametag{$^{2}$}}
\Email{sherbert@ucsd.edu}\\
\addr{$^{1}$Karlsruhe Institute of Technology, Germany}\\
\addr{$^{2}$University of California San Diego, CA, USA}\\
\addr{$^{*}$Equal contribution}
}

\begin{document}

\maketitle

\begin{abstract}%
\input{01_tex/00_Abstract}
\end{abstract}

\glsresetall%

\input{01_tex/01_Introduction}
\input{01_tex/02_Preliminaries}
\input{01_tex/03_time-invariant_CBF}
\input{01_tex/05_Simulation}
\input{01_tex/06_Conclusion}

\subsection*{Generative AI Use}

Generative AI tools were used for coding and for editing the text and figures. The authors reviewed and verified all AI-assisted content and take responsibility for the final content of the paper.

\bibliography{03_bib/references_manuel}

\newpage
\appendix
\input{01_tex/10_Appendix_Clock}
\input{01_tex/09_Appendix_SAC}
\input{01_tex/07_Appendix_Models}
\input{01_tex/08_Appendix_Results}

\end{document}

%% file: 00_config/abbreviations.tex
\newacronym{cbf}{CBF}{Control Barrier Function}
\newacronym{cbvf}{CBVF}{Control Barrier-Value Function}
\newacronym{ncbf}{NCBF}{Neural Control Barrier Function}
\newacronym{pncbf}{PNCBF}{Policy Neural Control Barrier Function}
\newacronym{ceg}{CEG}{Captivity-Escape Game}
\newacronym{qp}{QP}{Quadratic Program}
\newacronym{mpc}{MPC}{Model Predictive Control}
\newacronym{ilqr}{iLQR}{iterative Linear Quadratic Regulator}

\newacronym{hj}{HJ}{Hamilton-Jacobi}
\newacronym{hjb}{HJB}{Hamilton-Jacobi-Bellman}
\newacronym{vi}{VI}{Variational Inequality}
\newacronym{pde}{PDE}{Partial Differential Equation}
\newacronym{ode}{ODE}{Ordinary Differential Equation}
\newacronym{sdf}{SDF}{Signed Distance Function}
\newacronym{rk4}{RK4}{fourth-order Runge-Kutta}

\newacronym{rl}{RL}{Reinforcement Learning}
\newacronym{sac}{SAC}{Soft Actor-Critic}
\newacronym{dqn}{DQN}{Deep Q-Network}
\newacronym{td}{TD}{Temporal Difference}
\newacronym{mlp}{MLP}{Multilayer Perceptron}
\newacronym{relu}{ReLU}{Rectified Linear Unit}
\newacronym{pinn}{PINN}{Physics-Informed Neural Network}
\newacronym{siren}{SIREN}{Sinusoidal Representation Network}

\newacronym{iou}{IoU}{Intersection over Union}

%% file: 00_config/variables.tex
\newcommand{\state}{x}            %
\newcommand{\ctrl}{u}             %
\newcommand{\nomctrl}{\pi_{\mathrm{nom}}} %
\newcommand{\inputset}{\mathcal{U}} %
\newcommand{\dyn}{f}              %
\newcommand{\traj}{\xi}           %
\newcommand{\stime}{s}            %
\newcommand{\tvar}{t}             %
\newcommand{\cltime}{\eta}        %
\newcommand{\ttg}{\tau}           %
\newcommand{\horizon}{T}          %
\newcommand{\flow}{\Phi}          %
\newcommand{\stepsize}{\delta}    %

\newcommand{\margin}{l}           %
\newcommand{\pad}{p}              %
\newcommand{\admset}{\mathcal{A}} %
\newcommand{\safeset}{\mathcal{C}}%
\newcommand{\viabset}{\mathcal{S}}%
\newcommand{\domain}{\Omega}      %
\newcommand{\marginerr}{\varepsilon_{l}} %

\newcommand{\frate}{k}            %
\newcommand{\decay}{\gamma}       %
\newcommand{\slack}{\sigma}       %
\newcommand{\Bval}{B}             %
\newcommand{\hval}{h}             %
\newcommand{\hlearn}{\hat h}      %
\newcommand{\resid}{R}            %
\newcommand{\bexpr}{\varepsilon_{B}} %
\newcommand{\bandw}{b}            %
\newcommand{\nsamples}{M}         %
\newcommand{\sampleset}{\mathcal{X}} %
\newcommand{\gridk}{j}            %
\newcommand{\gridn}{j}            %
\newcommand{\nsteps}{K}           %
\newcommand{\valerr}{E}           %
\newcommand{\bellmanerr}{\varepsilon} %
\newcommand{\bellres}{r}          %
\newcommand{\tst}{\hat t_f}           %
\newcommand{\tsig}{\hat t_f^{R}}      %
\newcommand{\tpart}{\hat t_f^{\partial}} %

\newcommand{\critic}{Q}           %
\newcommand{\resnet}{N}           %
\newcommand{\policy}{\pi}         %
\newcommand{\actmean}{\mu}        %
\newcommand{\target}{y}           %
\newcommand{\entcoef}{\beta}      %
\newcommand{\entweight}{w}        %

\newcommand{\pos}{p}              %
\newcommand{\posx}{x}             %
\newcommand{\posy}{y}             %
\newcommand{\vel}{v}              %
\newcommand{\heading}{\theta}     %
\newcommand{\roll}{\phi}          %
\newcommand{\pitch}{\theta}       %
\newcommand{\yaw}{\psi}           %
\newcommand{\bodyrate}{\omega}    %
\newcommand{\rotmat}{\mathrm{Rot}}           %
\newcommand{\unitvec}{e}          %
\newcommand{\dist}{d}             %

%% file: 01_tex/00_Abstract.tex
Approximation errors in learned Control Barrier Functions (CBFs) can make the Quadratic Program (QP) of a safety filter infeasible. Relaxing the barrier condition with a slack improves feasibility, but it can allow the system to drift towards an obstacle.
Typical methods combining Hamilton-Jacobi reachability and Reinforcement Learning (RL) produce CBFs that are particularly vulnerable to this tradeoff, as they lack recovery guarantees outside of the certified set. In this work, we propose to use RL to instead learn Control Barrier-Value Functions (CBVFs), which we show are able to ease this trade-off thanks to desirable recovery properties. However, because the Bellman Equation for CBVFs does not contract, we solve it with finite-horizon RL, producing a time-dependent value function.
To obtain a time-invariant safety filter, we then freeze the learned value function at a time selected using empirical residuals. We also derive how much padding around the obstacle is needed for safety given some slack and an upper bound on the learning error. We first study a simple Dubins car example to illustrate how learning CBVFs alleviates this slack-drift trade-off. Further experiments on systems with up to 16 states demonstrate scalability and competitive performance compared with existing approaches.

%% file: 01_tex/01_Introduction.tex
\section{Introduction} \label{sec:Introduction}

\begin{figure}[t]
\centering
\includegraphics[width=0.85\linewidth]{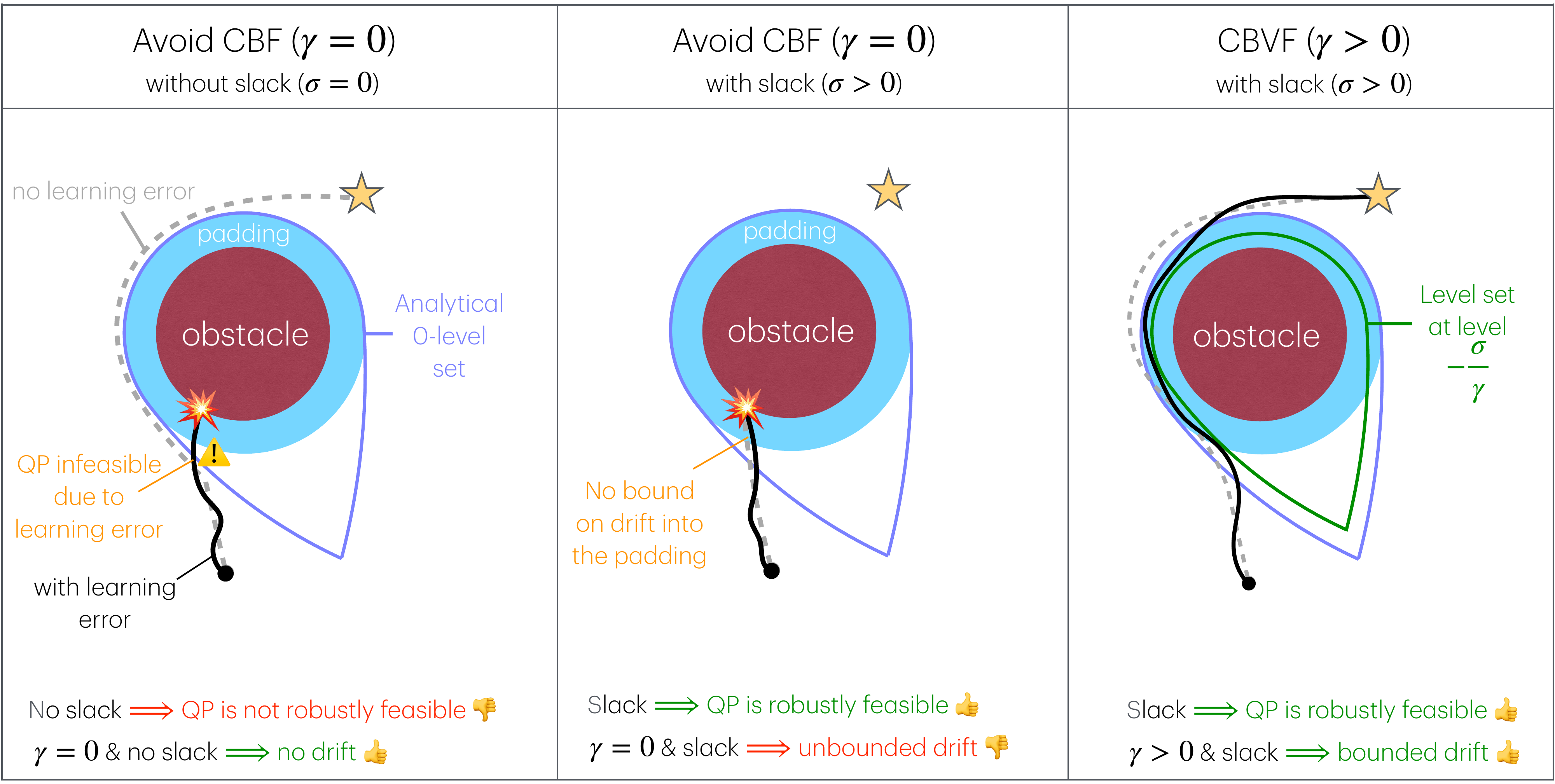}%
\caption{Learned avoid \gls{cbf} ($\decay=0$) versus learned \acrshort{cbvf} ($\decay>0$) for a Dubins car whose nominal controller steers through the obstacle towards the star. Left: without slack, the learning error renders the \gls{qp} infeasible, and the car may collide. Middle: a slack keeps the \gls{qp} feasible, but the avoid value may drift down without bound, so the car enters the padding and may still collide. Right: with the same slack, the \acrshort{cbvf} bounds the drift to its $(-\slack/\decay)$-level set, and the car passes the obstacle.}
\label{fig:dubins_pillar}
\end{figure}

\glspl{cbf} are a ubiquitous tool in control to ensure safety while minimally modifying a nominal controller \citep{ames.2017,ames.2019,hsu.2024}. Designing \glspl{cbf} by hand can be challenging, especially for systems with complex dynamics or safety specifications. As a result, deep learning tools for approximating \glspl{cbf} have become increasingly popular \citep{dawson.2023}. A particularly promising class of approaches combines actor--critic \gls{rl} with Bellman equations from \gls{hj} reachability \citep{fisac.2019,hsu.2021,oh.2026}.
The most common choice of \gls{hj} value function to learn is the avoid value \citep{hsu.2021}, i.e., the best achievable minimum future safety margin. Its barrier condition only requires that this avoid value does not decrease. The exact Bellman equation of the avoid value is not contracting; however, it can be approximated by a slowly contracting, discounted one \citep{fisac.2019}. Once learned, this \emph{avoid \gls{cbf}} can be deployed in a \gls{qp}-based safety filter.
One challenge with learned avoid \glspl{cbf} in general is that near the boundary of the safe set, arbitrarily small errors in the learned function %
can render the \gls{qp} of the safety filter infeasible. A common strategy is therefore to (1) enlarge the unsafe set so that a padding region separates the boundary of the safe set from the physical obstacle (see Fig.~\ref{fig:dubins_pillar}, blue) \citep{lin.2023,wabersich.2023}, and (2) add a slack term to the \gls{qp} to retain feasibility near and within the padded unsafe set \citep{kolathaya.2019}. This creates a  trade-off: more slack makes the \gls{qp} easier to satisfy, but also allows the system to drift down the safety margin more quickly (see Fig.~\ref{fig:dubins_pillar}, middle). The trade-off is particularly problematic for the avoid value since it only requires its value to be preserved, %
and with any slack there is no guarantee that the system will not drift across the padding region and collide with the obstacle.

In principle, the \gls{cbvf} \citep{choi.2021}
offers an alternative to using the avoid-value
function as a \gls{cbf}. Its formulation requires negative values to recover
exponentially, so states in the padding region return towards the padded safe set at a known
rate. Similar to the robustness results of \citet{xu.2015} and \citet{kolathaya.2019} for
\glspl{cbf} under bounded disturbances, this rate also limits how far the system can drift
into the padding region when a slack is introduced.  %
However, learning \glspl{cbvf} is challenging: the aforementioned rate makes the value
function anti-discounted, so it cannot be approximated with even slowly contracting Bellman
equations \citep{choi.2025}.

In this paper, we build on previous work that learns finite-horizon \glspl{cbvf} with
physics-informed neural networks \citep{kim.2025}, and learn them instead with \gls{rl}. The finite horizon ensures that the Bellman equation has a unique solution
despite the anti-discounting. Because the solution is a time-dependent value function, we select the evaluation time at which
it is frozen to obtain a time-invariant safety filter.
Our contributions are as follows:
\begin{enumerate}
    \setlength{\topsep}{0pt}
    \setlength{\partopsep}{0pt}
    \setlength{\itemsep}{0pt}
    \setlength{\parsep}{0pt}
    \setlength{\parskip}{0pt}
    \item We learn a finite-horizon \gls{cbvf} with the \gls{sac} method and derive from it a time-invariant \gls{cbf}-\gls{qp} safety filter together with a residual-based criterion for selecting an evaluation time at which the time-dependent \gls{cbvf} is frozen.
    \item We show that the positive recovery rate of the \gls{cbvf} bounds the loss in safety value caused by a uniformly bounded relaxation of the barrier condition. We derive conditions under which constraint padding compensates for this loss and a safe-set approximation error.
    \item In simulations of a Dubins car, we analyze in depth how the recovery rate of the \gls{cbvf} affects safety for states outside the padded safe set. We further demonstrate the applicability of the learned safety filter to systems with up to 16 state dimensions and compare it with existing methods.
\end{enumerate}

\subsection{Related Work}

Neural \gls{cbf} methods learn barrier functions directly,
including feasibility under input constraints
\citep{robey.2020,liu.2023,so.2024}.
Alternatively, reachability-based \gls{rl} learns
optimal safety values rather than certificates for
prescribed policies.
Discounted Bellman formulations enable contractive
safety and reach-avoid learning
\citep{akametalu.2018,fisac.2019,hsu.2021},
while \citet{oh.2026} learn robust state-action
barriers through adversarial \gls{rl}.

Physics-informed methods learn high-dimensional
\gls{hj} solutions \citep{bansal.2021,singh.2025},
including rate-parameterized \glspl{cbvf}
\citep{kim.2025}.
Stationary barriers can also be learned directly,
with architectures that enforce set inclusion
\citep{manda.2025,derajic.2026}.
Bellman-based methods use backward temporal curricula
\citep{feng.2026} or offline barrier recursions
\citep{tayal.2026}, while forward reachability provides
a contractive, barrier-compatible formulation
\citep{choi.2025}.
Predictive \glspl{cbf} combine constraint tightening
and terminal barriers to recover feasibility
\citep{wabersich.2023}.
Their learned approximations admit error-dependent
stability guarantees \citep{didier.2023,didier.2024},
while input-to-state safety characterizes the effects
of bounded disturbances on safe sets \citep{kolathaya.2019}.
For neural reachability, probabilistic verification
methods account for approximation errors in the learned
safe set \citep{lin.2023,lin.2024}.
These results motivate distinguishing errors in
safe-set approximation from violations of the
barrier condition.
Finite-horizon predictions can yield time-invariant
\glspl{cbf} under additional invariant-set and
controllability assumptions \citep{wiltz.2023},
while reachability-based refinement provides another
connection between safety values and barrier functions
\citep{tonkens.2022}.
More recently, \citet{nakamura.2026} examine the
compatibility of learned reachability values with
smooth optimization-based safety filtering.

%% file: 01_tex/02_Preliminaries.tex
\section{Preliminaries}\label{sec:prelim}

Consider the dynamical system
\begin{equation}
    \dot{\traj}(\stime)=\dyn(\traj(\stime),\ctrl(\stime)),
    \qquad \traj(\tvar)=\state,
    \quad \stime\in[\tvar,\tvar'],
    \label{eq:system}
\end{equation}
where $\state\in\mathbb R^n$ is the state and
$\ctrl\in\inputset\subset\mathbb R^m$ is the input, with
$\inputset$ compact and convex. We assume that $\dyn$ is continuous
and locally Lipschitz in $\state$, uniformly in $\ctrl$.
We denote the set of admissible control signals by
$\inputset_{[\tvar,\tvar']}:=\{\ctrl:[\tvar,\tvar']\to\inputset
\mid\ctrl\text{ is measurable}\}$.
Under these assumptions, for each initial time $\tvar$, state
$\state\in\mathbb R^n$, and control signal
$\ctrl\in\inputset_{[\tvar,\tvar']}$, there exists a unique
solution of \eqref{eq:system} satisfying
$\traj(\tvar)=\state$. We denote this solution by
$\traj(s ;\tvar,\state,\ctrl)$. State constraints and obstacles are represented by a bounded,
Lipschitz continuous margin function
$\margin:\mathbb{R}^n\to\mathbb{R}$, defining the admissible set
$
    \admset
    :=\{\state\in\mathbb{R}^n\mid \margin(\state)\geq0\}.
$
Thus, $\margin(\state)<0$ indicates a constraint violation.
We tighten the physical constraints by a padding $\pad\ge0$, which leaves a buffer for approximation errors of the learned value: the padded safety margin $\margin_p(\state):=\margin(\state)-\pad$ defines the padded admissible set $\admset_p:=\{\state\in\mathbb R^n\mid \margin_p(\state)\ge0\}\subseteq\admset$. Keeping the system in a forward-invariant subset of
$\admset_p$ ensures that the padded constraints remain satisfied, which motivates the following notion of a \gls{cbf}.

\begin{definition}[\gls{cbf}]
A continuously differentiable function
$\hval:\mathbb{R}^n\to\mathbb{R}$, with
$\safeset_h:=\{\state\in\mathbb{R}^n\mid \hval(\state)\geq0\}$,
is a \gls{cbf} for \eqref{eq:system} on the padded admissible set if $\safeset_h\subseteq\admset_p$ and $\exists \frate\geq0$\footnote{For simplicity and to facilitate comparison with
\glspl{cbvf}, we consider \glspl{cbf} with a linear decay rate $\frate>0$.
} such that
\begin{equation}
    \max_{u\in\mathcal{U}}
    \nabla \hval(\state)^\top \dyn(\state,\ctrl)
    \geq-\frate\,\hval(\state),
    \qquad\forall \state\in\safeset_h.
    \label{eq:cbf}
\end{equation}
\end{definition}
If $\nabla\hval\ne0$ on $\partial\safeset_h$, a feedback that enforces
$\nabla\hval(\state)^\top\dyn(\state,\ctrl)\ge-\frate\hval(\state)$
on $\safeset_h$ and yields a locally Lipschitz closed loop renders
this set forward invariant \citep{ames.2014}.
A \gls{cbf}-\gls{qp} minimally modifies the input of a nominal controller
$\nomctrl:\mathbb R^n\to\inputset$ to enforce the condition of \eqref{eq:cbf}; %
we state it directly with constant slack $\slack\ge0$ (without being longer forward invariant):
\begin{equation}
    \ctrl^\star(\state)
    \in\operatorname*{arg\,min}_{\ctrl\in\inputset}
    \|\ctrl-\nomctrl(\state)\|^2
    \quad\text{s.t.}\quad
    \nabla\hval(\state)^\top\dyn(\state,\ctrl)
    \ge-\frate\hval(\state)-\slack.
\label{eq:cbf_qp}
\end{equation}
For control-affine dynamics and polyhedral $\inputset$ (e.g., a box), \eqref{eq:cbf_qp} is a \gls{qp} and for $\slack=0$ it is the standard \gls{cbf}-\gls{qp} \citep{ames.2014}, which, as long as it is feasible, ensures
$\hval(\traj(\cltime))\ge e^{-\frate\cltime}\hval(\state_0)$.

Inspired by this exponential decay, \glspl{cbvf} \citep{choi.2021} build a decay rate $\decay\ge0$ directly into the \gls{hj} reachability formulation:

\begin{definition}[\gls{cbvf}]
For $\decay\geq0$, the \gls{cbvf}
$\Bval_\gamma:\mathbb{R}^n\times(-\infty,0]\to\mathbb{R}$
is defined as
\begin{equation}
    \Bval_\gamma(\state,\tvar)
    :=\max_{u\in\mathcal{U}_{[t,0]}}
    \min_{s\in[t,0]}
    e^{\gamma(s-t)}\margin_p(\traj(\stime;\tvar,\state,\ctrl)),
    \qquad \Bval_\gamma(\state,0)=\margin_p(\state).
    \label{eq:cbvf}
\end{equation}
\end{definition}

The \gls{cbvf} is the best achievable minimum of the weighted padded margin $e^{\decay(\stime-\tvar)}\margin_p$ along a trajectory; for $\decay=0$, it is the classical avoid-value function \citep{mitchell.2005}. Its zero-superlevel set is the finite-horizon viability kernel of $\admset_p$, i.e., the set of states from which the padded constraints can be satisfied until the terminal time\footnote{Viability kernel $\viabset(\tvar):=\{\state\in\mathbb R^n\mid\exists\ctrl\in\inputset_{[\tvar,0]}:\traj(\stime;\tvar,\state,\ctrl)\in\admset_p\ \forall\stime\in[\tvar,0]\}=\{\state\in\mathbb R^n\mid\Bval_\gamma(\state,\tvar)\ge0\}$ \citep{aubin.2009,choi.2021}; $\viabset(0)=\admset_p$ and $\viabset(\tvar')\subseteq\viabset(\tvar)$ for $\tvar'\le\tvar$.}.
As $\tvar\to-\infty$, it shrinks to the infinite-horizon viability kernel, which under standard viability assumptions is the maximal control-invariant subset of $\admset_p$ \citep{choi.2021}.
Where the limit is finite (for $\decay>0$, negative values can diverge to $-\infty$ \citep{choi.2025}), the limiting value is in general not differentiable and hence no \gls{cbf} in the classical sense; it is expected to be a viscosity \gls{cbf} for this set \citep[Remark~6]{hirsch.2025}, i.e., a continuous function that satisfies the barrier condition in the viscosity sense, which is equivalent to certifying control invariance of its superlevel sets with a bound on how fast the boundary is approached \citep[Thm.~2, Cor.~1]{hirsch.2025}.

As a consequence of its HJ variational inequality \citep[Thm.~3]{choi.2021}, the \gls{cbvf} satisfies, where differentiable, the time-dependent barrier condition
\begin{equation}
    \partial_t \Bval_\gamma(\state,\tvar)
    +\max_{u\in\mathcal{U}}
    \nabla_x \Bval_\gamma(\state,\tvar)^\top \dyn(\state,\ctrl)
    \geq-\decay \Bval_\gamma(\state,\tvar).
    \label{eq:cbvf_cbf}
\end{equation}
Along a trajectory whose input attains the maximum in \eqref{eq:cbvf_cbf}, $\tfrac{d}{d\stime}\Bval_\gamma(\traj(\stime),\stime)\ge-\decay \Bval_\gamma(\traj(\stime),\stime)$, hence
\begin{equation}
    \Bval_\gamma(\traj(\stime),\stime)\ge e^{-\gamma(s-t)}\Bval_\gamma(\state,\tvar).
    \label{eq:cbvf_recovery}
\end{equation}
For $\decay>0$, a negative value recovers at least exponentially fast towards the padded safe set, whereas the avoid value ($\decay=0$) is only prevented from decreasing.

%% file: 01_tex/03_time-invariant_CBF.tex
\section{Designing Time-Invariant Safety Filters by Learning Time-Dependent CBVFs}
\label{sec:problem}
\label{sec:cbvf_filters}

Our method learns a finite-horizon \gls{cbvf} and turns it into a time-invariant safety filter with a bounded slack in four steps:\par\medskip
\noindent
\resizebox{\linewidth}{!}{%
\begin{tikzpicture}[font=\footnotesize, blk/.style={draw, rounded corners=2pt, align=center, minimum height=.95cm, text width=2.75cm, inner sep=2pt}, >=latex]
\node[blk] (s1) at (0,0)    {\footnotesize \textbf{1.\ Learn} {\scriptsize(Sec.~\ref{sec:learning})}\\learn time-variant \gls{cbvf} $\hat\Bval(\state,\tvar)$};
\node[blk] (s2) at (3.3,0)  {\textbf{2.\ Freeze} {\scriptsize(Sec.~\ref{sec:frozen})}\\evaluation at $\tvar_f$: $\hlearn(\state)=\hat\Bval(\state,\tvar_f)$};
\node[blk] (s3) at (6.6,0)  {\textbf{3.\ Tune} {\scriptsize(Sec.~\ref{sec:residual})}\\slack for padding: $\slack\le\decay(\pad-\marginerr)$};
\node[blk] (s4) at (9.9,0)  {\textbf{4.\ Deploy} \\ \gls{cbf}-\gls{qp} \eqref{eq:cbf_qp} with $k=\gamma$};
\draw[->, thick] (s1) -- (s2); \draw[->, thick] (s2) -- (s3); \draw[->, thick] (s3) -- (s4);
\end{tikzpicture}}\par\medskip

\subsection{Learning the \gls{cbvf} with a Bellman Equation and \gls{sac}}
\label{sec:learning}

We learn the \gls{cbvf} \eqref{eq:cbvf} of the padded safety margin $\margin_p$ through a sampled-data Bellman formulation.
Let $\flow_\delta(\state,\ctrl)$ denote the state reached
after holding $\ctrl$ constant for $\stepsize>0$.
On the time grid $\tvar_\gridk=-\horizon+\gridk\stepsize$, $\gridk=0,\dots,\horizon/\stepsize$ (with $\horizon/\stepsize\in\mathbb N$), the sampled-data counterpart $\Bval_\delta$ of the \gls{cbvf} \eqref{eq:cbvf}, with inputs held constant over each step, satisfies
\begin{equation}
    \Bval_\delta(\state,\tvar)
    =\min\Big\{
        \margin_p(\state),\;
        e^{\gamma\delta}
        \max_{u\in\mathcal U}
        \Bval_\delta\big(\flow_\delta(\state,\ctrl),\tvar+\stepsize\big)
    \Big\}, \quad \Bval_\delta(\state,0)=\margin_p(\state).
\label{eq:backup}
\end{equation}
In contrast to the discount factor $<1$ of standard and discounted-reachability Bellman equations \citep{fisac.2019}, the factor $e^{\decay\stepsize}>1$ in \eqref{eq:backup} is an anti-discount: it amplifies the value of the successor state, encoding the exponential recovery \eqref{eq:cbvf_recovery}.
Because of this anti-discount, the Bellman operator on the right-hand side of \eqref{eq:backup} is not a contraction: in the supremum norm, it may expand differences by at most the factor $e^{\decay\stepsize}>1$, so value iteration towards a stationary value need not converge. %
We therefore solve \eqref{eq:backup} as a finite-horizon recursion with the terminal condition $\Bval_\delta(\state,0)=\margin_p(\state)$, which determines $\Bval_\delta$ uniquely by backward induction for every $\decay\ge0$.

\label{sec:rl}%
We approximate $\Bval_\delta$ with an adapted \gls{sac} learner \citep{haarnoja.2018}, which requires neither a prescribed safe controller nor safety labels. Twin critics $\critic_{\varphi_i}=\margin_p+\resnet_{\varphi_i}$, $i=1,2$, where $\resnet_{\varphi_i}(\state,\tvar,\ctrl)$ is a multilayer perceptron with parameters $\varphi_i$, are trained as residuals of the padded safety margin on a soft version of \eqref{eq:backup}: a tanh-squashed Gaussian actor $\policy_\vartheta$ with mean $\actmean_\vartheta$ replaces the maximization over $\ctrl$, and the terminal target is $\margin_p$ (target and losses in Appendix~\ref{app:sac}). Training states are drawn from a compact box $\domain\subset\mathbb R^n$ of the state space (sampling distribution in Appendix~\ref{app:sac}). The learned value and its state gradient, evaluated at the active critic $i$ are
\begin{equation}
    \hat \Bval(\state,\tvar):=\min_{i=1,2}\critic_{\varphi_i}\big(\state,\tvar,\actmean_\vartheta(\state,\tvar)\big),\qquad
    \nabla_x\hat \Bval=\nabla_x\critic_{\varphi_i}+D_x\actmean_\vartheta^\top\nabla_u\critic_{\varphi_i}.
    \label{eq:full_gradient}
\end{equation}

\subsection{Selection Criterion for the Time at Which to Freeze the Learned CBVF to Obtain a CBF}
\label{sec:frozen}
\label{sec:clock}
\label{sec:bellman}

To obtain a time-invariant safety filter,
we fix the time coordinate of the learned
function at $\tvar_f\in[-\horizon,0]$ and define the learned \gls{cbf}
\begin{equation}
    \hlearn(\state):=\hat \Bval(\state,\tvar_f).
    \label{eq:frozen_cbf}
\end{equation}
The natural choice is the longest horizon, $\tvar_f=-\horizon$: it is the usual choice in grid-based reachability, where the value is propagated backward until it converges, and, for an exact value, the slice closest to the stationary \gls{cbvf}. For a learned value, however, it is also the slice furthest from the terminal condition, where errors propagated through the non-contractive Bellman equation \eqref{eq:backup} are largest (on our benchmarks it is never the best choice, see Appendix~\ref{app:clock_rules}). We therefore select $\tvar_f$ as follows.

Freezing the clock removes the time derivative from the barrier condition of the learned \gls{cbvf}. Let $\bexpr(\state,\tvar):=-\big(\partial_t\hat\Bval(\state,\tvar)+\max_{\ctrl\in\inputset}\nabla_x\hat\Bval(\state,\tvar)^\top\dyn(\state,\ctrl)+\decay\hat\Bval(\state,\tvar)\big)$ denote the violation of the barrier condition~\eqref{eq:cbvf_cbf} by $\hat\Bval$. The exact \gls{cbvf} has $\bexpr\le0$, so $[\bexpr]_+$ is the \emph{learning error}, where $[z]_+:=\max\{0,z\}$. At every point $\state$ where $\hlearn$ is differentiable, we define the residual of the learned \gls{cbf} as the smallest nonnegative deficit in the time-invariant \gls{cbf} condition,
\begin{equation}
    \resid_\gamma(\state,\tvar_f):=
    \big[\bexpr(\state,\tvar_f)+\partial_t\hat\Bval(\state,\tvar_f)\big]_+
    =\Big[-\Big(\max_{\ctrl\in\inputset}\nabla \hlearn(\state)^\top \dyn(\state,\ctrl)+\decay \hlearn(\state)\Big)\Big]_+.
    \label{eq:frozen_residual}
\end{equation}
A zero residual means that an admissible input can satisfy the \gls{cbf} inequality at that state; a positive residual measures the unavoidable deficit. The time-invariant condition is thus violated by the learning error, present at every evaluation time, and by the temporal variation $\partial_t\hat\Bval$, which vanishes only for a stationary value.
While longer horizons may reduce temporal
variation as the value approaches stationarity,
the learning error $[\bexpr]_+$ may accumulate over the Bellman
recursion: for $\decay>0$, a uniform Bellman residual can grow with the time to go $\ttg=-\tvar$ like $e^{\gamma\tau}$ (\eqref{eq:errgrowth} in Appendix~\ref{app:bellman}). These competing effects motivate
selecting an evaluation time $\tvar_f$ rather than
using the longest horizon $T$.

\begin{selcrit}[Residual and Stationarity]\label{crit:tst}
We  select $\tvar_f$ using a sampled
criterion based only on the learned function
and the system dynamics. Given $\nsamples$ quasi-random
admissible states $\sampleset_\nsamples$, a band width
$\bandw>0$, and candidate times
$\mathcal T\subseteq[-\horizon,0]$, define
$
    \mathcal B_{t_f}
    :=\{\state\in\sampleset_\nsamples:
    -\bandw\leq\hat \Bval(\state,\tvar_f)<\bandw\}
$.
We select
\begin{equation}
    \tst:=
    \operatorname{arg\,min}_{\tvar_f\in\mathcal T}\;
    |\mathcal B_{\tvar_f}|^{-1}
    \textstyle\sum_{\state\in\mathcal B_{\tvar_f}}
    \bigl(
        \resid_\gamma(\state,\tvar_f)
        +|\partial_t\hat \Bval(\state,\tvar_f)|
    \bigr),
    \label{eq:tst}
\end{equation}
excluding empty bands. The first term
measures violations of the frozen barrier
condition, while the second favors
approximately stationary slices.
\end{selcrit}

\subsection{Using and Tuning Slack to Account for Learning Error}
\label{sec:residual}

The padding $\pad$ has to absorb two effects: the learning error by which the learned \gls{cbf} $\hlearn$ overestimates the padded margin, and the decrease of $\hlearn$ permitted by the slack. With $\decay>0$, the slack lets $\hlearn$ fall at most to $-\slack/\decay$, so the padding must cover both the learning error and $\slack/\decay$. This shows the trade-off in choosing $\slack$: a larger slack keeps the \gls{cbf}-\gls{qp} feasible on more states, whereas a smaller slack consumes less of the padding $p$. %
On the training box $\domain$ of Section~\ref{sec:rl}, $\Bval_\delta\le \margin_p$, so any part of $\hlearn$ above the padded margin is a learning error. Its supremum is the \emph{set-inclusion error} $\marginerr\ge0$:
\begin{equation}
    \marginerr:=\sup\nolimits_{\state\in\Omega}[\hlearn(\state)-\margin_p(\state)]_+,
    \qquad
    \safeset_p:=\{\state\in\domain:\hlearn(\state)\ge\marginerr-\pad\}.
    \label{eq:inclusion_error}
\end{equation}
Every state in $\safeset_p$ satisfies the physical constraints, since $\margin=\margin_p+\pad\ge \hlearn-\marginerr+\pad\ge0$; in particular, the learned set $\{\state\in\domain:\hlearn(\state)\ge0\}$ does if $\pad\ge\marginerr$. Invariance additionally requires the barrier condition: with $\hval=\hlearn$ and $\frate=\decay$, the \gls{cbf}-\gls{qp} \eqref{eq:cbf_qp} is feasible on $\safeset_p$ if
\begin{equation}
    \slack\ \ge\ \sup\nolimits_{\state\in\safeset_p}\resid_\gamma(\state,\tvar_f).
    \label{eq:sigma}
\end{equation}
Then, at each $\state\in\safeset_p$, there exists an admissible input satisfying the relaxed barrier condition
\begin{equation}
    \nabla \hlearn(\state)^\top \dyn(\state,\ctrl)
    \ge-\decay \hlearn(\state)-\slack
    \label{eq:relaxed_cbf}
\end{equation}
such that the \gls{cbf}-\gls{qp}~\eqref{eq:cbf_qp} is feasible on $\safeset_p$.
The following result gives a sufficient condition for the padding to absorb both the set-inclusion error and the residual slack, thereby ensuring safety. It extends the standard \gls{cbf} invariance argument to a relaxed barrier condition, in a similar vein to the approach %
taken in~\cite{kolathaya.2019}.

\begin{prop}[Safety under Residual Slack]
\label{prop:slack}
Let $\decay>0$, $\marginerr<\infty$ and  $\slack<\infty$ such that \eqref{eq:sigma} is satisfied. Let $\hlearn$ be continuously differentiable\footnote{Even with smooth activations, the learned \gls{cbf} $\hlearn$ has kinks where the twin-critic minimum switches and where $\margin_p$ has kinks. Barrier functions with such nonsmooth points are treated, e.g., in \citet{glotfelter.2017,hirsch.2025}.} with $\nabla \hlearn\neq0$ on $\{\hlearn=\marginerr-\pad\}\cap\domain$, and suppose $\safeset_p\subseteq\operatorname{int}\domain$. Suppose an admissible feedback satisfies \eqref{eq:relaxed_cbf} on $\safeset_p$ and yields a locally Lipschitz, forward-complete closed-loop trajectory $\traj(\cltime)$, $\traj(0)=\state_0\in\safeset_p$ (here $\cltime\ge0$ denotes the closed-loop time). If
\begin{equation}
    \pad\ge\marginerr+\frac{\slack}{\decay},
    \label{eq:padding_condition}
\end{equation}
then $\safeset_p$ is forward invariant and $\traj(\cltime)\in\admset$ for all $\cltime\ge0$.\footnote{Proposition~\ref{prop:slack} also covers constraint-specific paddings. If $\margin=\min_i\margin_i$ and the constraints are padded individually, $\margin_p=\min_i(\margin_i-\pad_i)$, then $\margin\ge\margin_p+\pad_{\min}$ with $\pad_{\min}:=\min_i\pad_i$, and the proof holds with $\pad\mathrel{\widehat{=}}\pad_{\min}$ in $\safeset_p$ and in \eqref{eq:padding_condition}.}
\end{prop}

\begin{proof}
Let $\tilde \hval:=\hlearn+\pad-\marginerr$, so that $\safeset_p=\{\state\in\domain:\tilde \hval(\state)\ge0\}$. On $\safeset_p$, \eqref{eq:relaxed_cbf} and \eqref{eq:padding_condition} give
$
    \nabla\tilde \hval^\top \dyn
    \ge-\decay \hlearn-\slack
    =-\decay\tilde \hval+\decay(\pad-\marginerr)-\slack
    \ge-\decay\tilde \hval,
$
so $\tilde \hval$ satisfies the time-invariant \gls{cbf} condition on $\safeset_p$. In particular, $\frac{d}{d\cltime}\tilde \hval(\traj(\cltime))\ge0$ on $\{\tilde \hval=0\}$. Since $\safeset_p\subseteq\operatorname{int}\domain$, this level set is the boundary of $\safeset_p$, and Nagumo's theorem \citep{blanchini.1999} yields forward invariance of $\safeset_p$. Hence $\traj(\cltime)\in\safeset_p\subseteq\admset$ for all $\cltime\ge0$.
\end{proof}
Under the assumptions of Proposition~\ref{prop:slack},
integrating \eqref{eq:relaxed_cbf} yields
\begin{equation}
    \hlearn(\traj(\cltime))\ge
    e^{-\gamma\eta}\hlearn(\state_0)
    -\frac{\slack}{\decay}
    \bigl(1-e^{-\gamma\eta}\bigr).
    \label{eq:recovery_bound}
\end{equation}
Equivalently, $\hlearn(\traj(\cltime))+\slack/\decay\ge e^{-\gamma\eta}\bigl(\hlearn(\state_0)+\sigma/\decay\bigr)$: the slack keeps the exponential recovery \eqref{eq:cbvf_recovery} of the \gls{cbvf} at the same rate $\decay$, but shifts its target from the zero level to $-\slack/\decay$. For $\slack=0$, \eqref{eq:recovery_bound} reduces to \eqref{eq:cbvf_recovery}; for $\hlearn<-\slack/\decay$, the value still recovers, while the lower bound converges to $-\slack/\decay$ instead of $0$. Fig.~\ref{fig:dubins_pillar} (right) sketches the corresponding $(-\slack/\decay)$-level set for the \gls{cbvf} with slack.
The padding condition
\eqref{eq:padding_condition} ensures that this
limiting level lies above the physical-safety
threshold $\marginerr-\pad$.
Thus, $\marginerr$ reduces the
available safety margin, while $\slack/\decay$
bounds the additional loss permitted by the
relaxed barrier condition.\footnote{
In contrast, for $\decay=0$, the relaxed condition
only yields
$
    \hlearn(\traj(\cltime))\ge \hlearn(\state_0)-\sigma\cltime,
$
so the value may drift down at rate $\slack$ without limit, as the avoid value with slack does in Fig.~\ref{fig:dubins_pillar}.}
Proposition~\ref{prop:slack} requires $\slack$ to bound the residual on $\safeset_p$ and the padding to satisfy $\slack/\decay\le \pad-\marginerr$. In high dimensions, neither $\marginerr$ in \eqref{eq:inclusion_error} nor the supremum in \eqref{eq:sigma} can be computed. Sampled estimates are dominated by rare states, and for our learned values the sampled supremum exceeds the padding budget. We therefore treat $\slack$ as a tuning parameter with two opposing effects: a larger slack keeps the \gls{qp} feasible more often, but it also lowers the level $-\slack/\decay$ towards which the value may decrease in \eqref{eq:recovery_bound}, so the filter tolerates a closer approach to the constraints. In practice, safety is therefore expected to be highest at an intermediate slack. %

%% file: 01_tex/05_Simulation.tex
\section{Simulation}
\label{sec:sim}
We start by examining the framework proposed in Section~\ref{sec:cbvf_filters} on a Dubins car (cf. Section~\ref{sec:dubins}). We use this low-dimensional system because its exact values can be computed. This ground truth permits a more targeted analysis:  it allows us %
 to identify starting states of particular interest: states outside the padded viability kernel but inside the physical one.
 From these states, the system will inevitably enter the padding region, yet there exists some controller that is capable of preventing a collision with the obstacle.
On this example, we vary the evaluation time and the slack and evaluate the safety and \gls{qp} feasibility of the learned filters. For the benchmarks with 12 to 16 states (cf. Section~\ref{sec:benchmarks}), no such ground truth is available; there we compare the safety of the learned filters with baselines.

\subsection{Recovery under a Relaxed Filter}
\label{sec:dubins}

\begin{figure}[t]
\centering
\input{02_fig/dubins_sigma/tikz/dubins_sigma.tex}%
\caption{Dubins car behind an obstacle: share of starts with $\hlearn(\state_0)\ge-\pad$ kept safe by the filters with $\hlearn$ (five seeds, mean $\pm$ standard deviation). (a)~Over the slack $\slack$ at $\tst$, starts in the padding ring (distance to the obstacle below $\pad$). (b)~Rollouts whose \gls{qp} is feasible at every step with $\hlearn<0$, over $\slack$ at $\tst$. Exact $\hval$: Appendix~\ref{app:dubins_pillar}.}
\label{fig:dubins_sigma}
\end{figure}
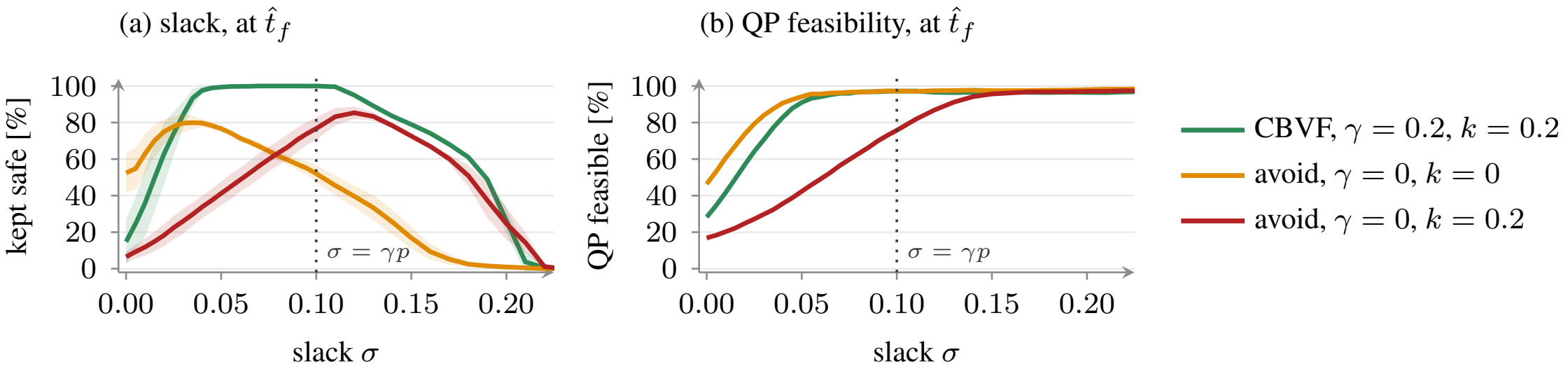

In the first scenario, depicted in Fig.~\ref{fig:dubins_pillar}, %
a Dubins car %
must pass a circular obstacle under a nominal controller $\nomctrl$ that ignores the obstacle. With padding $\pad=0.5$, we compute the exact \gls{cbf} $\hval$ by grid-based \gls{hj} reachability, both for the avoid value ($\decay=0$) and for the \gls{cbvf} ($\decay=0.2$). For each rate $\decay$, we also learn a \gls{cbf} $\hlearn$ with the method of Section~\ref{sec:cbvf_filters} for 50 training calls, using five training seeds.
We obtain each $\hlearn$ by freezing the learned value at the evaluation time $\tst$ selected by the criterion~\eqref{eq:tst}. For $\decay=0.2$ and $\slack=0.05$, this keeps $99.4\%$ of the covered starts ($\hlearn(\state_0)\ge-\pad$, Appendix~\ref{app:dubins_pillar}) safe on average over the seeds, compared with $99.7\%$ at the best evaluated time of each seed, selected on the same starts (Appendix~\ref{app:clock_rules}).
Thus, the criterion~\eqref{eq:tst}, which uses only the learned network, selects an evaluation time that performs almost as well as the best one found by analyzing closed-loop rollouts of different times $t_f$.\footnote{With slack, the \gls{cbvf} filter keeps at least $95\%$ of the starts safe for all $\tvar_f\in[-3.5,-1.5]$, which suggests that $\hat\Bval$ is approximately stationary there, so the result is not sensitive to the exact choice. Towards $\tvar_f=-5$, it decreases more mildly, to $84\%$, consistent with learning errors $[\bexpr]_+$ that accumulate with the time to go (Appendix~\ref{app:bellman}). Appendix~\ref{app:clock_rules} gives further examples in which the closed loop depends more strongly on $\tvar_f$ and the criterion still selects a well-performing evaluation time.}

For all starts in the padding zone at which the exact \gls{cbf} satisfies $\hval(\state_0)\ge-\pad$,
the filters with the exact $\hval$ keep every trajectory safe without slack ($\slack=0$), both with the avoid-value filter ($\frate=\decay=0$) and with the \gls{cbvf} filter ($\frate=\decay=0.2$), and the \gls{qp} is feasible at every step with $\hval<0$ (Appendix~\ref{app:dubins_pillar}). As discussed in Section~\ref{sec:Introduction}, the missing recovery of the avoid value is therefore not a problem for the exact $\hval$\footnote{One could switch the safety filter from $\frate>0$ inside the padded safe set to $\frate=0$ outside. Without such a switch, i.e., with $\frate=0.2$ everywhere, even the exact $\hval$ of the avoid value keeps only $5.8\%$ of the starts in our scenario safe.}; it becomes relevant for the learned $\hlearn$. Without slack, the \gls{qp} with $\hlearn$ of the avoid value ($\frate=\gamma = 0$) becomes infeasible at some step with $\hlearn<0$ in $54\%$ of the rollouts, and only $52\%$ of its starts are kept safe when the nominal input $\nomctrl(\state)$ is applied whenever the \gls{qp} is infeasible.\footnote{We deliberately choose this fallback to highlight the problem of infeasibility, which we believe is often neglected. A common choice is to apply the maximally safe input, i.e., the input that maximizes $\dot\hval$, whenever the \gls{qp} is infeasible. In our experiments, however, learned CBFs that produce infeasibility more frequently often achieve good safety rates, since the maximally safe input acts as a backup controller at every infeasible step; the safety rate then no longer reflects how often the \gls{qp} is infeasible.
We also provide the results for a maximally safe backup for comparison.}
Increasing the slack makes the \gls{qp} feasible more often (Fig.~\ref{fig:dubins_sigma}(b)), but the share of starts kept safe increases only up to $85\%$ ($\frate=0.2$, $\slack=0.12$) (Fig.~\ref{fig:dubins_sigma}(a)), since the slack allows the value to decrease, as sketched in the middle panel of Fig.~\ref{fig:dubins_pillar}. The exponential recovery learned by $\hlearn$ of the \gls{cbvf}, in contrast, bounds this decrease. For an exact value ($\marginerr=0$) whose residual condition~\eqref{eq:sigma} holds, Proposition~\ref{prop:slack} admits slacks up to the nominal budget $\slack=\decay\pad=0.1$; for the learned value, a positive inclusion error lowers this bound to $\decay(\pad-\marginerr)$, and the residual condition holds only approximately.\footnote{For $\slack=0.1$, the residual condition~\eqref{eq:sigma} holds on $97\%$ of $2^{18}$ quasi-random states in the padding zone, $-\pad\le\hlearn<0$ (mean over the five seeds). The sampled inclusion error is $\marginerr=0.07$--$0.14$ over the seeds ($2^{20}$ states plus local maximization), so Proposition~\ref{prop:slack} admits $\slack\le\decay(\pad-\marginerr)\approx0.07$--$0.09$, which covers $\slack=0.05$ but not $\slack=0.1$. Both quantities are sampled estimates; we therefore treat $\decay\pad$ as a nominal budget and examine the slack empirically.}
With increasing slack, both the \gls{qp} feasibility and the share of starts kept safe increase up to the nominal budget $\slack=\decay\pad=0.1$: the share rises from $15\%$ without slack to at least $99.5\%$ for $0.055\le\slack\le0.11$, with $91\%$ ($\slack=0.05$) and $97\%$ ($\slack=0.1$) of the rollouts feasible at every step with $\hlearn<0$. Beyond this budget, the slack overrides the recovery of the \gls{cbvf}, and the share drops ($95\%$ at $\slack=0.12$, $26\%$ at $0.2$). The avoid-value filter with $\frate=0.2$ reaches its best share at a similar slack, but without the recovery property it does not keep all starts safe at any slack.  For further analysis, see Appendix~\ref{app:dubins_pillar}.

\subsection{Scaling to Higher-Dimensional Systems}
\label{sec:benchmarks}

We evaluate a 12D quadrotor in a room with three pillars (362 scenarios in which the nominal control $\nomctrl$ crashes), a four-vehicle multi-Dubins collision scenario (12D, 1872 failing starts), and the F16 ground-collision avoidance benchmark of \citet{so.2024} (16D, 2000 starts under a constant dive command). We compare with a \gls{dqn}-based \gls{cbvf} learner (the same value recursion with discrete inputs), a \gls{pinn}-based \gls{cbvf} learner \citep{kim.2025}, \gls{pncbf} \citep{so.2024} and a \gls{ncbf} trained with hinge losses on the barrier conditions in the style of \citet{robey.2020} (settings in Appendix~\ref{app:benchmarks}). As in Section~\ref{sec:dubins}, the quadrotor and multi-Dubins certificates use the padding $\pad=0.5$\footnote{This large padding excludes a large part of the physically safe state space from the certified set, so that only a subset of the test starts is certified (Appendix~\ref{app:benchmarks}).} and the \gls{sac}- and \gls{dqn}-based values are evaluated after 50 training calls; on the F16, all certificates are trained in the setting of the original \gls{pncbf} implementation.\footnote{\label{fn:f16}On the F16, all certificates are trained on the F16 GCAS task of the original \gls{pncbf} implementation \citep{so.2024}, with its training box and its nominal PID controller, except that half of the training states (for \gls{pncbf}, half of the rollout starts) are drawn from a recoverable near-level box, the PID set point of \gls{pncbf} is 350\,ft, and the \gls{sac}-\gls{cbvf} uses ReLU instead of softplus activations.}  All filters use $\frate=0.2$, time-dependent certificates are frozen at their own $\tst$, and we report the share of certified starts ($\hval(\state_0)\ge0$) that stay physically safe over 15\,s (F16: 10\,s), with the nominal $\nomctrl$ and with the maximizing fallback $\ctrl\in\operatorname{arg\,max}_{\ctrl'\in\inputset}\nabla\hval(\state)^\top\dyn(\state,\ctrl')$.  Our \gls{sac}-\gls{cbvf} and its avoid-value ablation are evaluated without slack and with a slack: on multi-Dubins with $\slack=\decay\pad/2=0.05$, half the nominal budget of Proposition~\ref{prop:slack}, as in Section~\ref{sec:dubins}; on the quadrotor, whose tilt limits are padded by only $0.1$, and on F16 ($\pad=0.1$), with the nominal budget $\slack=\decay\pad_{\min}=0.02$. The baselines are used without slack ($\slack=0$), as they are designed for the hard barrier condition and a slack does not help the baselines: on multi-Dubins with $\slack=0.05$, the \gls{dqn}-based, \gls{pinn}-based and \gls{pncbf} filters keep $5.7\%$, $21.3\%$ and $19.0\%$ of their certified starts safe with the nominal fallback $\nomctrl$, compared with $4.3\%$, $25.4\%$ and $19.2\%$ without slack. %

\begin{table}[t]\footnotesize
\centering
\caption{Certified starts kept safe [\%] over 15\,s (F16: 10\,s) by the \gls{cbf}-\gls{qp} filter, with the nominal input $\ctrl = \nomctrl(\state)$ / the maximizing input $\ctrl\in\operatorname{arg\,max}_{\ctrl'\in\inputset}\nabla\hval(\state)^\top\dyn(\state,\ctrl')$  where the \gls{qp} is infeasible; number of certified starts in parentheses. Full results in Appendix~\ref{app:benchmarks}.}
\label{tab:std2}
\begin{tabular}{lccc}
\toprule
Certificate & Multi-Dubins (12D) & Quadrotor (12D) & F16 (16D)\textsuperscript{\ref{fn:f16}} \\
\midrule
\textbf{\gls{sac}-\gls{cbvf} (ours)} & \textbf{42.1} / \textbf{92.8} (1588) & \textbf{69.6} / \textbf{100} (56) & \textbf{88.4} / 98.9 (1989) \\
\gls{sac}, avoid value, $\slack>0$ & 22.6 / 85.3 (1853) & 56.3 / 97.9 (48) & 15.9 / 52.0 (1991) \\
\gls{sac}, avoid value, $\slack=0$ & 21.7 / 87.7 (1853) & 58.3 / \textbf{100} (48) & 17.6 / 61.8 (1991) \\
\gls{dqn}-\gls{cbvf} & 4.3 / 81.4 (1870) & 50.0 / 42.4 (66) & 4.6 / 14.6 (1988) \\
\gls{pinn}-based & 25.4 / 31.6 (1872) & 0.9 / 0.0 (108) & 0.1 / 0.1 (2000) \\
\gls{pncbf} & 19.2 / 74.5 (1419) & 30.6 / 83.7 (49) & -- / \textbf{99.9} (1995) \\
\gls{ncbf} & -- (0) & 0.0 / 0.0 (18) & 1.7 / 0.1 (2000) \\
\bottomrule
\end{tabular}
\end{table}
With the nominal fallback $\nomctrl$, the \gls{sac}-\gls{cbvf} with slack $\slack=0.05$ (quadrotor and F16: $\slack=0.02$) keeps the largest share of its certified starts safe on all three benchmarks (Table~\ref{tab:std2}); with the maximizing fallback, it keeps almost all of them safe, comparable with \gls{pncbf}. The gap to the avoid-value ablation is large on all three benchmarks for the nominal fallback, consistent with the recovery mechanism of Section~\ref{sec:dubins}.
The difference between the fallbacks points to \gls{qp} feasibility as an important failure mode: with the nominal fallback, every infeasible step lets the system continue towards the constraint, and along the runs of the baselines the \gls{qp} is infeasible more often than for our certificate (Appendix~\ref{app:benchmarks}). The \gls{dqn}-based, \gls{pinn}-based and \gls{ncbf} certificates additionally certify many starts that they cannot keep safe even with the maximizing fallback, i.e., they overestimate the invariant set.

%% file: 02_fig/dubins_sigma/tikz/dubins_sigma.tex
\begingroup
\definecolor{fRed}{HTML}{B22222}\definecolor{fOrange}{HTML}{E08A00}\definecolor{fGreen}{HTML}{2E8B57}\definecolor{fInk}{HTML}{3A3A3A}
\begin{tikzpicture}[font=\scriptsize]
\begin{axis}[name=b, at={(0,0)}, anchor=north west, width=.27\linewidth, height=.12\linewidth, scale only axis, xmin=-0.004, xmax=0.225, ymin=-2, ymax=104, axis lines=left, axis line style={black!45, line width=.5pt}, tick style={black!45, line width=.5pt}, tick align=outside, major tick length=2pt, ylabel shift=-3pt, ymajorgrids, grid style={black!10, line width=.4pt}, clip=true, ytick={0,20,40,60,80,100}, xtick={0,0.05,0.1,0.15,0.2}, xticklabel style={/pgf/number format/.cd, fixed, fixed zerofill, precision=2},
 xlabel={slack $\sigma$}, ylabel={kept safe [\%]}, title={(a) slack, at $\tst$}, title style={font=\scriptsize, at={(0,1)}, anchor=south west, inner xsep=0pt, align=left}]
\addplot[fill=fGreen, fill opacity=0.15, draw=none, forget plot] coordinates {(0,27.287) (0.005,38.896) (0.01,54.35) (0.015,68.149) (0.02,79.894) (0.025,86.169) (0.03,91.31) (0.035,98.546) (0.04,99.698) (0.045,100.19) (0.05,100.17) (0.055,100.15) (0.06,100.26) (0.065,100.2) (0.07,100) (0.075,100) (0.08,100) (0.085,100) (0.09,100) (0.095,100.03) (0.1,100) (0.11,100.11) (0.12,95.427) (0.13,89.756) (0.14,84.221) (0.15,79.605) (0.16,74.736) (0.17,68.528) (0.18,62.713) (0.19,50.199) (0.2,33.555) (0.21,9.6134) (0.22,1.2735) (0.23,0.97382) (0.24,0.74909) (0.24,-0.28613) (0.23,-0.37196) (0.22,-0.48642) (0.21,-2.2047) (0.2,19.055) (0.19,47.516) (0.18,59.308) (0.17,67.585) (0.16,73.5) (0.15,78.302) (0.14,82.843) (0.13,88.505) (0.12,94.583) (0.11,99.055) (0.1,100) (0.095,99.925) (0.09,100) (0.085,100) (0.08,100) (0.075,100) (0.07,100) (0.065,99.476) (0.06,99.326) (0.055,99.341) (0.05,98.626) (0.045,97.682) (0.04,95.493) (0.035,88.207) (0.03,76.989) (0.025,61.761) (0.02,46.029) (0.015,31.219) (0.01,17.556) (0.005,10.335) (0,2.2574)} -- cycle;
\addplot[fGreen, line width=1.25pt] coordinates {(0,14.772) (0.005,24.616) (0.01,35.953) (0.015,49.684) (0.02,62.961) (0.025,73.965) (0.03,84.149) (0.035,93.377) (0.04,97.595) (0.045,98.935) (0.05,99.398) (0.055,99.746) (0.06,99.792) (0.065,99.838) (0.07,100) (0.075,100) (0.08,100) (0.085,100) (0.09,100) (0.095,99.977) (0.1,100) (0.11,99.582) (0.12,95.005) (0.13,89.13) (0.14,83.532) (0.15,78.954) (0.16,74.118) (0.17,68.057) (0.18,61.01) (0.19,48.857) (0.2,26.305) (0.21,3.7043) (0.22,0.39352) (0.23,0.30093) (0.24,0.23148)};
\addplot[fill=fOrange, fill opacity=0.15, draw=none, forget plot] coordinates {(0,63.024) (0.005,66.156) (0.01,73.795) (0.015,78.939) (0.02,81.863) (0.025,83.364) (0.03,84.762) (0.035,83.621) (0.04,81.983) (0.045,80.209) (0.05,78.107) (0.055,75.861) (0.06,73.213) (0.065,71.271) (0.07,69.146) (0.075,66.847) (0.08,64.154) (0.085,62.193) (0.09,60.303) (0.095,58.87) (0.1,56.5) (0.11,51.03) (0.12,45.585) (0.13,40.292) (0.14,32.369) (0.15,22.972) (0.16,13.573) (0.17,8.1299) (0.18,3.6519) (0.19,2.4554) (0.2,1.4259) (0.21,0.80264) (0.22,0) (0.23,0) (0.24,0) (0.24,0) (0.23,0) (0.22,0) (0.21,0.16946) (0.2,0.43922) (0.19,0.5859) (0.18,1.2517) (0.17,2.2044) (0.16,5.067) (0.15,10.841) (0.14,18.787) (0.13,26.579) (0.12,33.713) (0.11,40.083) (0.1,47.603) (0.095,51.143) (0.09,54.125) (0.085,56.93) (0.08,59.225) (0.075,61.999) (0.07,64.762) (0.065,67.334) (0.06,69.563) (0.055,72.794) (0.05,75.206) (0.045,76.504) (0.04,77.526) (0.035,76.177) (0.03,74.603) (0.025,72.407) (0.02,68.171) (0.015,61.438) (0.01,52.184) (0.005,43.349) (0,41.903)} -- cycle;
\addplot[fOrange, line width=1.25pt] coordinates {(0,52.463) (0.005,54.753) (0.01,62.989) (0.015,70.189) (0.02,75.017) (0.025,77.885) (0.03,79.682) (0.035,79.899) (0.04,79.754) (0.045,78.356) (0.05,76.657) (0.055,74.327) (0.06,71.388) (0.065,69.302) (0.07,66.954) (0.075,64.423) (0.08,61.689) (0.085,59.561) (0.09,57.214) (0.095,55.006) (0.1,52.052) (0.11,45.556) (0.12,39.649) (0.13,33.435) (0.14,25.578) (0.15,16.906) (0.16,9.3197) (0.17,5.1671) (0.18,2.4518) (0.19,1.5206) (0.2,0.93254) (0.21,0.48605) (0.22,0) (0.23,0) (0.24,0)};
\addplot[fill=fRed, fill opacity=0.15, draw=none, forget plot] coordinates {(0,9.475) (0.005,13.145) (0.01,16.49) (0.015,20.212) (0.02,24.248) (0.025,28.844) (0.03,32.843) (0.035,35.932) (0.04,40.004) (0.045,43.532) (0.05,47.766) (0.055,51.854) (0.06,55.219) (0.065,59.127) (0.07,63.202) (0.075,66.636) (0.08,70.016) (0.085,73.498) (0.09,77.177) (0.095,80.111) (0.1,82.953) (0.11,87.892) (0.12,88.709) (0.13,85.727) (0.14,79.795) (0.15,73.939) (0.16,67.952) (0.17,62.563) (0.18,56.713) (0.19,47.155) (0.2,33.433) (0.21,19.742) (0.22,2.4323) (0.23,0) (0.24,0) (0.24,0) (0.23,0) (0.22,-0.19396) (0.21,8.8254) (0.2,15.887) (0.19,27.679) (0.18,45.02) (0.17,57.613) (0.16,65.919) (0.15,71.229) (0.14,76.835) (0.13,80.992) (0.12,81.995) (0.11,78.526) (0.1,70.512) (0.095,67.604) (0.09,63.981) (0.085,59.684) (0.08,56.605) (0.075,53.108) (0.07,49.256) (0.065,45.594) (0.06,42.089) (0.055,38.001) (0.05,34.638) (0.045,31.218) (0.04,27.577) (0.035,23.54) (0.03,19.136) (0.025,16.05) (0.02,12.392) (0.015,9.6232) (0.01,7.2235) (0.005,5.4641) (0,3.5037)} -- cycle;
\addplot[fRed, line width=1.25pt] coordinates {(0,6.4894) (0.005,9.3045) (0.01,11.857) (0.015,14.918) (0.02,18.32) (0.025,22.447) (0.03,25.989) (0.035,29.736) (0.04,33.79) (0.045,37.375) (0.05,41.202) (0.055,44.928) (0.06,48.654) (0.065,52.36) (0.07,56.229) (0.075,59.872) (0.08,63.311) (0.085,66.591) (0.09,70.579) (0.095,73.857) (0.1,76.732) (0.11,83.209) (0.12,85.352) (0.13,83.36) (0.14,78.315) (0.15,72.584) (0.16,66.936) (0.17,60.088) (0.18,50.867) (0.19,37.417) (0.2,24.66) (0.21,14.284) (0.22,1.1192) (0.23,0) (0.24,0)};
\addplot[fInk, line width=.7pt, dotted] coordinates {(0.1,-2) (0.1,104)};
\node[anchor=south west, inner sep=1pt, font=\tiny, text=fInk] at (axis cs:0.103,1) {$\sigma=\gamma p$};
\end{axis}
\begin{axis}[name=cc, at={(b.north east)}, anchor=north west, xshift=.09\linewidth, width=.27\linewidth, height=.12\linewidth, scale only axis, xmin=-0.004, xmax=0.225, ymin=-2, ymax=104, axis lines=left, axis line style={black!45, line width=.5pt}, tick style={black!45, line width=.5pt}, tick align=outside, major tick length=2pt, ylabel shift=-3pt, ymajorgrids, grid style={black!10, line width=.4pt}, clip=true, ytick={0,20,40,60,80,100}, xtick={0,0.05,0.1,0.15,0.2}, xticklabel style={/pgf/number format/.cd, fixed, fixed zerofill, precision=2},
 xlabel={slack $\sigma$}, ylabel={QP feasible [\%]}, title={(b) QP feasibility, at $\tst$}, title style={font=\scriptsize, at={(0,1)}, anchor=south west, inner xsep=0pt, align=left}]
\addplot[fGreen, line width=1.25pt] coordinates {(0,28.239) (0.005,34.631) (0.01,41.717) (0.015,49.226) (0.02,56.843) (0.025,64.163) (0.03,70.555) (0.035,77.229) (0.04,82.844) (0.045,87.758) (0.05,90.997) (0.055,93.243) (0.06,94.115) (0.065,95.182) (0.07,95.97) (0.075,96.013) (0.08,96.739) (0.085,96.878) (0.09,96.831) (0.095,97.113) (0.1,97.183) (0.11,97.277) (0.12,96.549) (0.13,96.385) (0.14,96.573) (0.15,96.901) (0.16,96.784) (0.17,96.502) (0.18,96.432) (0.19,96.573) (0.2,96.432) (0.21,96.362) (0.22,96.714) (0.23,96.972) (0.24,97.183)};
\addplot[fOrange, line width=1.25pt] coordinates {(0,46.323) (0.005,53.224) (0.01,60.657) (0.015,67.215) (0.02,73.634) (0.025,79.299) (0.03,83.891) (0.035,87.53) (0.04,90.721) (0.045,92.538) (0.05,94.195) (0.055,95.652) (0.06,95.628) (0.065,96.173) (0.07,96.314) (0.075,96.637) (0.08,96.778) (0.085,96.777) (0.09,97.103) (0.095,97.326) (0.1,97.244) (0.11,97.059) (0.12,97.426) (0.13,97.505) (0.14,97.706) (0.15,97.483) (0.16,97.463) (0.17,97.502) (0.18,97.684) (0.19,97.745) (0.2,98.009) (0.21,98.252) (0.22,98.233) (0.23,98.456) (0.24,98.353)};
\addplot[fRed, line width=1.25pt] coordinates {(0,16.833) (0.005,18.333) (0.01,20.256) (0.015,22.224) (0.02,24.756) (0.025,27.164) (0.03,29.776) (0.035,32.289) (0.04,35.614) (0.045,38.753) (0.05,42.339) (0.055,45.823) (0.06,49.166) (0.065,52.587) (0.07,56.457) (0.075,59.737) (0.08,63.033) (0.085,66.292) (0.09,69.918) (0.095,72.953) (0.1,75.767) (0.11,81.816) (0.12,86.957) (0.13,91.164) (0.14,94.154) (0.15,95.648) (0.16,96.232) (0.17,96.798) (0.18,96.795) (0.19,96.856) (0.2,97.059) (0.21,97.099) (0.22,97.424) (0.23,97.26) (0.24,97.302)};
\addplot[fInk, line width=.7pt, dotted] coordinates {(0.1,-2) (0.1,104)};
\node[anchor=south west, inner sep=1pt, font=\tiny, text=fInk] at (axis cs:0.103,1) {$\sigma=\gamma p$};
\end{axis}
\begin{axis}[at={(cc.east)}, anchor=west, xshift=.02\linewidth, hide axis, width=1pt, height=1pt, scale only axis, xmin=0, xmax=1, ymin=0, ymax=1,
 legend columns=1, legend style={at={(0,0.5)}, anchor=west, draw=none, fill=none, font=\scriptsize, row sep=1pt}, legend cell align=left]
\addlegendimage{fGreen, line width=1.3pt} \addlegendentry{CBVF, $\gamma=0.2$, $k=0.2$}
\addlegendimage{fOrange, line width=1.3pt} \addlegendentry{avoid, $\gamma=0$, $k=0$}
\addlegendimage{fRed, line width=1.3pt} \addlegendentry{avoid, $\gamma=0$, $k=0.2$}
\end{axis}
\end{tikzpicture}
\endgroup

%% file: 01_tex/06_Conclusion.tex
\section{Conclusion}\label{sec:conclusion}
{In this work, we proposed one approach to learning CBVFs using RL.
A primary benefit of doing so is to increase QP feasibility via the use of slack without permitting the system to drift unboundedly towards an obstacle.
In this respect, CBVFs can ease this feasibility-drift trade-off compared with traditional avoid value functions.
In particular, the ability to bound the drift, even under slack, arises from CBVF's guarantees on recovery outside of the certified set, which the avoid value functions lack.
However, learning CBVFs creates unique challenges due to their anti-discounted Bellman equations.
In this work, we have dealt with such challenges by using finite horizon RL to produce a time-varying value function and subsequently freezing the CBVF's time argument via a heuristic approach.
Other methods certainly exist and require further study.
For practical use in real-world robotic systems, future work is also required to determine how these methods adapt to out-of-distribution shift and sim-to-real-gap.
Whether the recovery ability of CBVFs is useful for such purposes remains an interesting but so far under-explored question.
}

%% file: 01_tex/10_Appendix_Clock.tex
\section{Error Analysis and Evaluation-Time Selection}
\label{app:clock}

\subsection{Bellman Residual Propagation}
\label{app:bellman}

The backup \eqref{eq:backup} has Lipschitz factor $e^{\gamma\delta}>1$ for $\decay>0$, so errors can be amplified with the time to go. Define the Bellman residual
\begin{equation}
    \bellres_{\mathrm B}(\state,\tvar):=\hat \Bval(\state,\tvar)
    -\min\Big\{\margin_p(\state),e^{\gamma\delta}\max_{\ctrl\in\inputset}
    \hat \Bval\big(\flow_\delta(\state,\ctrl),\tvar+\stepsize\big)\Big\},
    \label{eq:app_bellman_residual}
\end{equation}
let $\horizon=\nsteps\stepsize$, and let $\domain$ be invariant under every sampled transition.
If $|\hat \Bval(\state,0)-\margin_p(\state)|\le\bellmanerr_0$ and $|\bellres_{\mathrm B}|\le\bellmanerr$ on $\domain$ at all nonterminal grid times, the value error $\valerr(\tvar):=\sup_{\state\in\domain}|\hat \Bval(\state,\tvar)-\Bval_\delta(\state,\tvar)|$ obeys $\valerr(\tvar)\le e^{\gamma\delta}\valerr(\tvar+\stepsize)+\bellmanerr$, since $\min\{\margin_p,\cdot\}$ and $\max_\ctrl$ are nonexpansive in the supremum norm. Unrolling this recursion gives, at $\tvar=-\gridn\stepsize$ with $\ttg=-\tvar$ and $\decay>0$,
\begin{equation}
    \valerr(\tvar)\le e^{\gamma\tau}\bellmanerr_0+\bellmanerr\,\frac{e^{\gamma\tau}-1}{e^{\gamma\delta}-1}.
    \label{eq:errgrowth}
\end{equation}
For $\decay=0$, the same recursion gives $\valerr(-\gridn\stepsize)\le\bellmanerr_0+\gridn\bellmanerr$. Since $\Bval_\delta\le\margin_p$, $\valerr$ also bounds the inclusion error $\marginerr$ of \eqref{eq:inclusion_error}. The bound controls values only, not the differential residual $\resid$ of \eqref{eq:frozen_residual}, which the safety argument of Section~\ref{sec:residual} therefore uses directly.

\subsection{How to Choose the Evaluation Time}
\label{app:clock_rules}
\begin{figure}[t]
\centering
\input{02_fig/frozen_clock_schematic/tikz/residual_budget_schematic.tex}
\caption{Schematic error terms of \eqref{eq:sigma_split} over the frozen evaluation time $\tvar_f\in[-T_{\max},0]$, where $T_{\max}$ is the longest horizon shown; the value is trained on $[-\horizon,0]$ with $\horizon=T_{\max}$ except in (b). Black: the bound \eqref{eq:sigma_split} on $\sup R$; in (d), $\sup R$ itself. (a)~Adequate horizon and training: an interior minimum appears. (b)~Training horizon too short: the minimum occurs at $\tvar_f=-\horizon$. (c)~Undertraining: the larger barrier violation shifts the minimum to shorter horizons. (d)~Nonstationary long-horizon slice: the time variation does not enter $\resid$, so $\tsig=-\horizon$, whereas a stationarity preference selects an interior $\tst$.}
\label{fig:residual_schematic}
\end{figure}
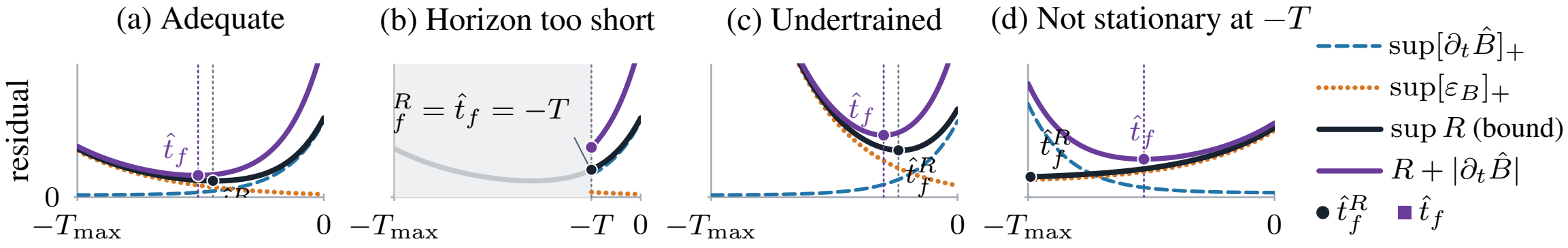

The frozen residual is bounded by the learning error and the temporal variation,
\begin{equation}
    \resid_\gamma(\state,\tvar_f)=\big[\bexpr(\state,\tvar_f)+\partial_t\hat \Bval(\state,\tvar_f)\big]_+
    \le\big[\bexpr(\state,\tvar_f)\big]_+ +\big[\partial_t\hat \Bval(\state,\tvar_f)\big]_+ .
    \label{eq:sigma_split}
\end{equation}
The two terms can depend differently on $\tvar_f$ (Fig.~\ref{fig:residual_schematic}), which motivates combining the frozen residual with a stationarity term.

We compare $\tst$ (Selection Criterion (Residual and Stationarity), Section~\ref{sec:clock}) with three other rules that use only the learned value and the dynamics, with the band $\mathcal B_{\tvar_f}$ and samples of Section~\ref{sec:clock} and $\tvar_f\in\mathcal T=\{-5,-4.9,\ldots,-0.1\}$.
\begin{selcrit}[Longest Horizon]\label{crit:default}
$\tvar_f=-\horizon$.
\end{selcrit}
\begin{selcrit}[Frozen Residual]\label{crit:tsig}
$\tsig:=\operatorname{arg\,min}_{\tvar_f\in\mathcal T}\,|\mathcal B_{\tvar_f}|^{-1}\textstyle\sum_{\state\in\mathcal B_{\tvar_f}}\resid_\gamma(\state,\tvar_f)$.
\end{selcrit}
\begin{selcrit}[Stationarity]\label{crit:tpart}
$\tpart:=\operatorname{arg\,min}_{\tvar_f\in\mathcal T}\,|\mathcal B_{\tvar_f}|^{-1}\textstyle\sum_{\state\in\mathcal B_{\tvar_f}}|\partial_t\hat\Bval(\state,\tvar_f)|$.
\end{selcrit}
\noindent The stationarity term is heuristic: stationarity is sufficient in the exact case, but not necessary for a frozen slice to satisfy the \gls{cbf} condition.

\begin{figure}[ht]
\centering
\input{02_fig/dubins_sigma/tikz/dubins_time.tex}%
\caption{Dubins car: starts with $\hlearn(\state_0)\ge-\pad$ kept safe over the evaluation time $\tvar_f$ at $\slack=0.05$ (five seeds, mean $\pm$ standard deviation, nominal fallback); $\times$ and thin vertical lines: $\tst$ of each seed; dashed, right axis: the criterion~\eqref{eq:tst}.}
\label{fig:dubins_time}
\end{figure}
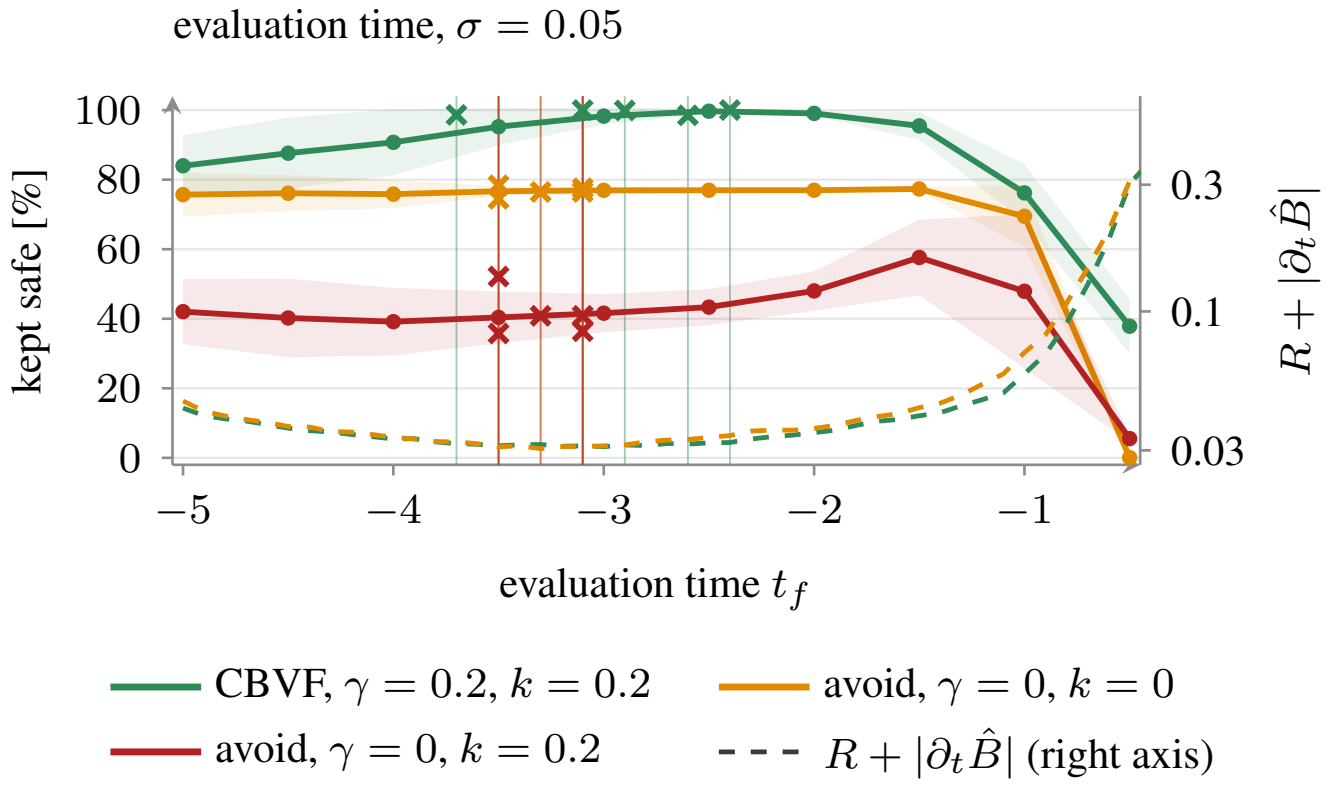

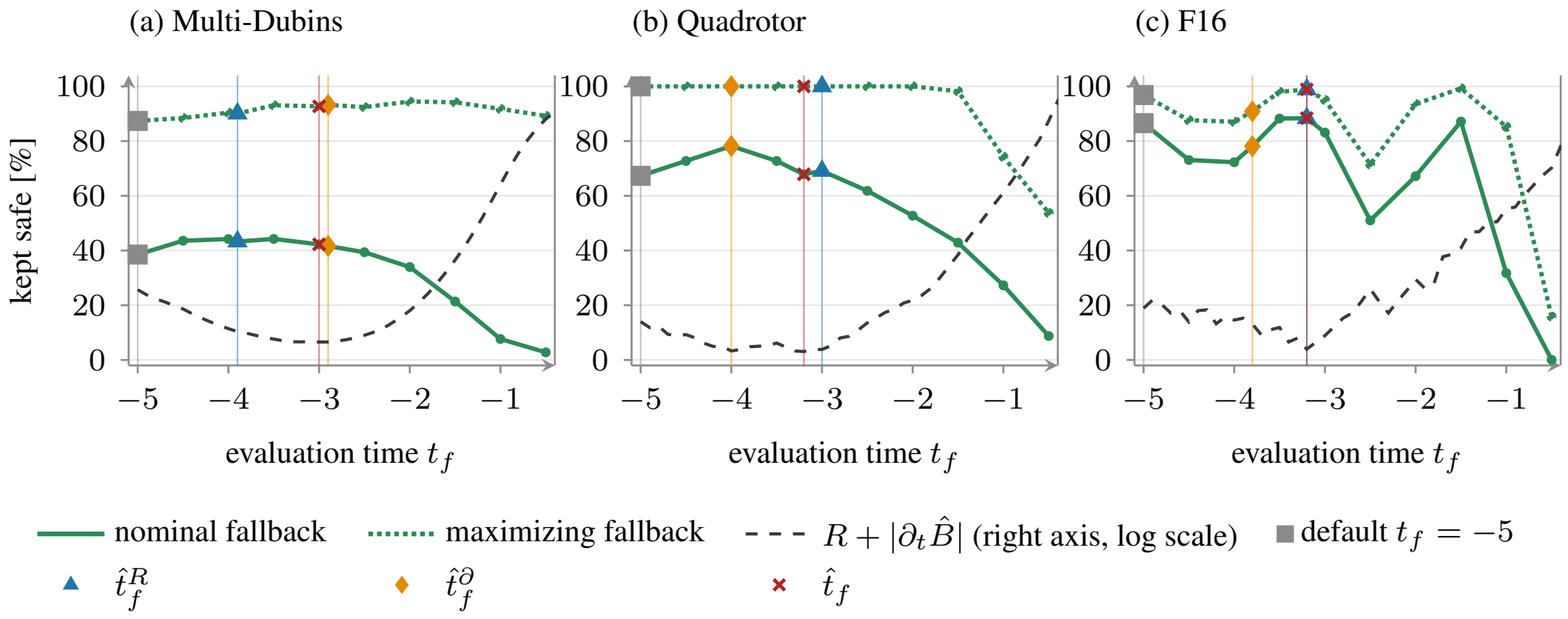
\begin{figure}[t]
\centering
\input{02_fig/clock_rules/tikz/clock_rules.tex}%
\caption{Clock rules on the networks of Table~\ref{tab:std2} ($\frate=0.2$, $\slack=0.05$, F16: $\slack=0.02$; unlike Table~\ref{tab:std2}, the quadrotor also at $\slack=0.05$): certified starts kept safe at the frozen evaluation time $\tvar_f$ with the nominal (solid) and the maximizing fallback (dotted); markers: the times selected by the rules (on F16, $\tsig=\tst$); dashed, right axis: the criterion~\eqref{eq:tst}. Each $\tvar_f$ certifies its own set of starts.}
\label{fig:clock_rules}
\end{figure}

On the Dubins car (Fig.~\ref{fig:dubins_time}), $\tst$ keeps $99.4\%$ of the starts safe, against $99.7\%$ at the best evaluated time of each seed and $84\%$ at the default. On the other benchmarks (Fig.~\ref{fig:clock_rules}), no rule is best everywhere: on multi-Dubins all rules lie within a few points and above the default; on F16, $\tst=\tsig$ selects the best evaluated time for the nominal fallback ($88.4\%$), whereas $\tpart$ selects a poor one ($78.1\%$); on the quadrotor at $\slack=0.05$, $\tpart$ is better than $\tst$ with the nominal fallback ($78.2\%$ versus $67.9\%$, on about 50 certified starts). Averaged over these three benchmarks, $\tst$ is the most robust choice (nominal / maximizing fallback $66.2/97.2\%$, against $66.9/96.3\%$ for $\tsig$, $66.0/94.7\%$ for $\tpart$ and $64.1/94.7\%$ for the default).

%% file: 02_fig/frozen_clock_schematic/tikz/residual_budget_schematic.tex
\begingroup
\def\rbTmax{5}          %
\def\rbTb{1}            %
\def\rbGamma{0.2}       %
\def\rbPad{0.1}         %
\def\rbaTV{0.05}  \def\rbaLAMBDA{1.3}  \def\rbaFLOOR{0.0015}
\def\rbaRHO{0.002} \def\rbaMU{0.55}
\def\rbaEZ{0.005} \def\rbaEINF{0.03}   \def\rbaBETA{0.8}
\def\rbcRHO{0.008} \def\rbcMU{0.75}
\def\rbcEZ{0.02}  \def\rbcEINF{0.09}   \def\rbcBETA{0.8}   %
\def\rbdDZ{0.012} \def\rbdDA{0.035} \def\rbdDK{0.6}
\def\rbdGAP{0.002}   %
\def\rbdNZ{0.003} \def\rbdNA{0.06}  \def\rbdNK{1.2}
\def\rbYtop{0.09}       %
\def\rbYbot{0.42}       %
\def\rbStep{0.05}       %
\def\rbReserve{3.6cm}  %
\definecolor{rbBlue}{HTML}{2375A8}
\definecolor{rbOrange}{HTML}{D97824}
\definecolor{rbBlack}{HTML}{18232F}
\definecolor{rbRed}{HTML}{B22222}
\definecolor{rbGray}{HTML}{5A636B}
\definecolor{rbLight}{HTML}{C3C8CD}
\definecolor{rbGreen}{HTML}{2E8B57}
\definecolor{rbAxis}{HTML}{A6ADB4}
\definecolor{rbShade}{HTML}{EEF0F2}
\definecolor{rbPurple}{HTML}{6A3D9A}
\pgfplotsset{
 rbaxis/.style={
  scale only axis, width={(\linewidth-\rbReserve-3*.045\linewidth)/4}, height=.085\linewidth,
  scaled y ticks=false, scaled x ticks=false,
  xmin=-\rbTmax, xmax=0, axis lines=left, axis line style={rbAxis, line width=.5pt, -},
  tick style={rbAxis, line width=.5pt}, major tick length=2pt,
  tick label style={font=\scriptsize}, label style={font=\footnotesize},
  title style={font=\footnotesize, yshift=-2pt},
  xtick={-\rbTmax,0}, xticklabels={}, clip=true, no marks, samples=161, smooth,
  every axis plot/.append style={line cap=round, line join=round}},
 rbtop/.style={rbaxis, ymin=0, ymax=\rbYtop, ytick={0}, yticklabels={}, xticklabels={$-T_{\max}$,$0$}},
 rbbot/.style={rbaxis, ymin=0, ymax=\rbYbot, ytick={0,\rbPad}, yticklabels={},
  xticklabels={$-T_{\max}$,$0$}}}
\tikzset{
 rbtv/.style={rbBlue, line width=1pt, dash pattern=on 3.2pt off 1.8pt},
 rbrho/.style={rbOrange, line width=1.3pt, dash pattern=on 0.1pt off 1.9pt},
 rbsig/.style={rbBlack, line width=1.5pt},
 rbsiggam/.style={rbBlack, line width=.9pt},
 rbeps/.style={rbRed, line width=.9pt, dash pattern=on 3.2pt off 1.8pt},
 rbbud/.style={rbRed, line width=1.5pt},
 rbpad/.style={rbGray, line width=.7pt, dash pattern=on 4pt off 1.5pt on .6pt off 1.5pt},
 rbref/.style={rbLight, line width=1.4pt},
 rbmin/.style={densely dotted, rbBlack!60, line width=.5pt},
 rbdot/.style={only marks, mark=*, mark size=1.6pt, mark options={draw=white, line width=.4pt}},
 rbnote/.style={font=\scriptsize, inner sep=1pt},
 rbns/.style={rbBlue, line width=.9pt, dash pattern=on 3pt off 1.5pt on .6pt off 1.5pt},
 rbst/.style={rbPurple, line width=1.4pt},
}
\def\rbArgmin#1#2#3#4{%
 \xdef\rbBest{16000}\xdef#4{#2}%
 \pgfmathtruncatemacro\rbN{round(((#3)-(#2))/\rbStep)}%
 \foreach \rbk in {0,...,\rbN}{%
  \pgfmathsetmacro\rbX{(#2)+\rbStep*\rbk}%
  \pgfmathsetmacro\rbV{#1(\rbX)}%
  \pgfmathtruncatemacro\rbLess{\rbV<\rbBest}%
  \ifnum\rbLess=1 \xdef\rbBest{\rbV}\xdef#4{\rbX}\fi}}
\def\rbBelow#1#2#3#4#5#6#7{%
 \xdef#7{0}\xdef#5{#2}\xdef#6{#2}%
 \pgfmathtruncatemacro\rbN{round(((#3)-(#2))/\rbStep)}%
 \foreach \rbk in {0,...,\rbN}{%
  \pgfmathsetmacro\rbX{(#2)+\rbStep*\rbk}%
  \pgfmathtruncatemacro\rbIn{#1(\rbX)<=(#4)}%
  \ifnum\rbIn=1 \ifnum#7=0 \xdef#5{\rbX}\xdef#7{1}\fi \xdef#6{\rbX}\fi}}
\def\rbkey#1{\tikz[baseline=-.6ex]\draw[line cap=round, #1] (0,0) -- (6mm,0);}%
\begin{tikzpicture}[font=\footnotesize,
 declare function={
  rbST(\rbt,\rbpa,\rbpl,\rbpf) = \rbpa*exp(\rbpl*\rbt) + \rbpf;%
  rbSR(\rbt,\rbpr,\rbpm) = \rbpr*exp(-\rbpm*\rbt);
  rbEP(\rbt,\rbpe,\rbpi,\rbpb) = \rbpe + (\rbpi-\rbpe)*(1-exp(\rbpb*\rbt));
  rbTa(\rbt) = rbST(\rbt,\rbaTV,\rbaLAMBDA,\rbaFLOOR);
  rbRa(\rbt) = rbSR(\rbt,\rbaRHO,\rbaMU);
  rbSa(\rbt) = rbTa(\rbt) + rbRa(\rbt);
  rbEa(\rbt) = rbEP(\rbt,\rbaEZ,\rbaEINF,\rbaBETA);
  rbBa(\rbt) = rbEa(\rbt) + rbSa(\rbt)/\rbGamma;
  rbTc(\rbt) = rbTa(\rbt);%
  rbRc(\rbt) = rbSR(\rbt,\rbcRHO,\rbcMU);
  rbSc(\rbt) = rbTc(\rbt) + rbRc(\rbt);
  rbEc(\rbt) = rbEP(\rbt,\rbcEZ,\rbcEINF,\rbcBETA);
  rbBc(\rbt) = rbEc(\rbt) + rbSc(\rbt)/\rbGamma;
  rbRd(\rbt) = \rbdDZ + \rbdDA*exp(\rbdDK*\rbt);
  rbNd(\rbt) = \rbdNZ + \rbdNA*exp(-\rbdNK*(\rbt+\rbTmax));
  rbXd(\rbt) = rbRd(\rbt) + rbNd(\rbt);
  rbXa(\rbt) = rbSa(\rbt) + rbTa(\rbt);%
  rbXc(\rbt) = rbSc(\rbt) + rbTc(\rbt);
 }]
\rbArgmin{rbSa}{-\rbTmax}{0}{\rbTsigA}
\rbArgmin{rbSa}{-\rbTb}{0}{\rbTsigB}
\rbArgmin{rbSc}{-\rbTmax}{0}{\rbTsigC}
\rbArgmin{rbRd}{-\rbTmax}{0}{\rbTsigD}
\rbArgmin{rbXd}{-\rbTmax}{0}{\rbTstD}
\rbArgmin{rbXa}{-\rbTmax}{0}{\rbTstA}
\rbArgmin{rbXa}{-\rbTb}{0}{\rbTstB}
\rbArgmin{rbXc}{-\rbTmax}{0}{\rbTstC}
\pgfmathsetmacro\rbTsigDshow{max(\rbTsigD,-\rbTmax+0.05)}%
\begin{groupplot}[group style={group size=4 by 1, horizontal sep=.045\linewidth,
 yticklabels at=edge left}]
\nextgroupplot[rbtop, title={(a) Adequate},
 ylabel={residual}, ylabel style={yshift=-3pt}, yticklabels={$0$}]
\addplot[rbmin] coordinates {(\rbTsigA,0) (\rbTsigA,\rbYtop)};
\addplot[rbtv, domain=-\rbTmax:0]  {rbTa(x)};
\addplot[rbrho, domain=-\rbTmax:0] {rbRa(x)};
\addplot[rbsig, domain=-\rbTmax:0] {rbSa(x)};
\addplot[rbmin, rbPurple] coordinates {(\rbTstA,0) (\rbTstA,\rbYtop)};
\addplot[rbst, domain=-\rbTmax:0] {rbXa(x)};
\addplot[rbdot, rbBlack] coordinates {(\rbTsigA,{rbSa(\rbTsigA)})};
\addplot[only marks, mark=square*, mark size=1.7pt, mark options={draw=white, line width=.4pt}, rbPurple] coordinates {(\rbTstA,{rbXa(\rbTstA)})};
\node[rbnote, anchor=north west] at (axis cs:\rbTsigA+0.05,{rbSa(\rbTsigA)-0.02*\rbYtop}) {$\tsig$};
\node[rbnote, anchor=south east, text=rbPurple] at (axis cs:\rbTstA-0.05,{rbXa(\rbTstA)+0.03*\rbYtop}) {$\tst$};
\nextgroupplot[rbtop, title={(b) Horizon too short}, xtick={-\rbTmax,-\rbTb,0}, xticklabels={$-T_{\max}$,$-T$,$0$}]
\fill[rbShade] (axis cs:-\rbTmax,0) rectangle (axis cs:-\rbTb,\rbYtop);
\addplot[rbref, domain=-\rbTmax:0] {rbSa(x)};
\addplot[rbmin] coordinates {(\rbTsigB,0) (\rbTsigB,\rbYtop)};
\addplot[rbtv, domain=-\rbTb:0]  {rbTa(x)};
\addplot[rbrho, domain=-\rbTb:0] {rbRa(x)};
\addplot[rbsig, domain=-\rbTb:0] {rbSa(x)};
\addplot[rbst, domain=-\rbTb:0] {rbXa(x)};
\addplot[rbdot, rbBlack] coordinates {(\rbTsigB,{rbSa(\rbTsigB)})};
\addplot[only marks, mark=square*, mark size=1.7pt, mark options={draw=white, line width=.4pt}, rbPurple] coordinates {(\rbTstB,{rbXa(\rbTstB)})};
\node[rbnote, anchor=south east] (lab) at (axis cs:\rbTsigB-0.35,0.45*\rbYtop) {$\tsig=\tst=-T$};
\draw[rbGray, line width=.4pt] (lab.south east) -- (axis cs:\rbTsigB-0.04,{rbSa(\rbTsigB)+0.02*\rbYtop});
\nextgroupplot[rbtop, title={(c) Undertrained}]
\addplot[rbmin] coordinates {(\rbTsigC,0) (\rbTsigC,\rbYtop)};
\addplot[rbtv, domain=-\rbTmax:0]  {rbTc(x)};
\addplot[rbrho, domain=-\rbTmax:0] {rbRc(x)};
\addplot[rbsig, domain=-\rbTmax:0] {rbSc(x)};
\addplot[rbmin, rbPurple] coordinates {(\rbTstC,0) (\rbTstC,\rbYtop)};
\addplot[rbst, domain=-\rbTmax:0] {rbXc(x)};
\addplot[rbdot, rbBlack] coordinates {(\rbTsigC,{rbSc(\rbTsigC)})};
\addplot[only marks, mark=square*, mark size=1.7pt, mark options={draw=white, line width=.4pt}, rbPurple] coordinates {(\rbTstC,{rbXc(\rbTstC)})};
\node[rbnote, anchor=north west] at (axis cs:\rbTsigC+0.05,{rbSc(\rbTsigC)-0.02*\rbYtop}) {$\tsig$};
\node[rbnote, anchor=south east, text=rbPurple] at (axis cs:\rbTstC-0.05,{rbXc(\rbTstC)+0.03*\rbYtop}) {$\tst$};
\nextgroupplot[rbtop, title={(d) Not stationary at $-T$}]
\addplot[rbmin, rbPurple] coordinates {(\rbTstD,0) (\rbTstD,\rbYtop)};
\addplot[rbtv, domain=-\rbTmax:0] {rbNd(x)};%
\addplot[rbrho, domain=-\rbTmax:0] {rbRd(x)-\rbdGAP};
\addplot[rbsig, domain=-\rbTmax:0] {rbRd(x)};
\addplot[rbst, domain=-\rbTmax:0] {rbXd(x)};
\addplot[rbdot, rbBlack] coordinates {(\rbTsigDshow,{rbRd(\rbTsigDshow)})};
\addplot[only marks, mark=square*, mark size=1.7pt, mark options={draw=white, line width=.4pt}, rbPurple] coordinates {(\rbTstD,{rbXd(\rbTstD)})};
\node[rbnote, anchor=south west] at (axis cs:\rbTsigDshow+0.1,{rbRd(\rbTsigDshow)+0.025*\rbYtop}) {$\tsig$};
\node[rbnote, anchor=south, text=rbPurple] at (axis cs:\rbTstD,{rbXd(\rbTstD)+0.04*\rbYtop}) {$\tst$};
\end{groupplot}
\node[anchor=west, font=\scriptsize, inner sep=0pt, align=left] at ([xshift=4mm]group c4r1.east) {%
 \rbkey{rbtv}~$\sup[\partial_t\hat B]_+$\\[2pt]
 \rbkey{rbrho}~$\sup[\bexpr]_+$\\[2pt]
 \rbkey{rbsig}~$\sup R$ (bound)\\[2pt]
 \rbkey{rbst}~$R+|\partial_t\hat B|$\\[2pt]
 \tikz[baseline=-.6ex]\fill[rbBlack] (0,0) circle (.5ex);~$\tsig$\quad
 \tikz[baseline=-.6ex]\fill[rbPurple] (-.5ex,-.5ex) rectangle (.5ex,.5ex);~$\tst$};
\end{tikzpicture}
\endgroup

%% file: 02_fig/dubins_sigma/tikz/dubins_time.tex
\begingroup
\definecolor{fRed}{HTML}{B22222}\definecolor{fOrange}{HTML}{E08A00}\definecolor{fGreen}{HTML}{2E8B57}\definecolor{fInk}{HTML}{3A3A3A}
\begin{tikzpicture}[font=\scriptsize]
\begin{axis}[name=a, at={(0,0)}, anchor=north west, width=.42\linewidth, height=.16\linewidth, scale only axis, xmin=-5.05, xmax=-0.45, axis lines=left, axis line style={black!45, line width=.5pt}, tick style={black!45, line width=.5pt}, tick align=outside, major tick length=2pt, ylabel shift=-3pt, ymajorgrids, grid style={black!10, line width=.4pt}, clip=true, ymin=-2, ymax=104, ytick={0,20,40,60,80,100}, xtick={-5,-4,-3,-2,-1}, xlabel={evaluation time $t_f$}, ylabel={kept safe [\%]},
 title={evaluation time, $\sigma=0.05$}, title style={font=\scriptsize, at={(0,1)}, anchor=south west, inner xsep=0pt, align=left}]
\addplot[fGreen, opacity=.45, line width=.35pt, forget plot] coordinates {(-2.4,-2) (-2.4,104)};
\addplot[fGreen, opacity=.45, line width=.35pt, forget plot] coordinates {(-2.6,-2) (-2.6,104)};
\addplot[fGreen, opacity=.45, line width=.35pt, forget plot] coordinates {(-2.9,-2) (-2.9,104)};
\addplot[fGreen, opacity=.45, line width=.35pt, forget plot] coordinates {(-3.7,-2) (-3.7,104)};
\addplot[fGreen, opacity=.45, line width=.35pt, forget plot] coordinates {(-3.1,-2) (-3.1,104)};
\addplot[fOrange, opacity=.45, line width=.35pt, forget plot] coordinates {(-3.5,-2) (-3.5,104)};
\addplot[fOrange, opacity=.45, line width=.35pt, forget plot] coordinates {(-3.1,-2) (-3.1,104)};
\addplot[fOrange, opacity=.45, line width=.35pt, forget plot] coordinates {(-3.1,-2) (-3.1,104)};
\addplot[fOrange, opacity=.45, line width=.35pt, forget plot] coordinates {(-3.5,-2) (-3.5,104)};
\addplot[fOrange, opacity=.45, line width=.35pt, forget plot] coordinates {(-3.3,-2) (-3.3,104)};
\addplot[fRed, opacity=.45, line width=.35pt, forget plot] coordinates {(-3.5,-2) (-3.5,104)};
\addplot[fRed, opacity=.45, line width=.35pt, forget plot] coordinates {(-3.1,-2) (-3.1,104)};
\addplot[fRed, opacity=.45, line width=.35pt, forget plot] coordinates {(-3.1,-2) (-3.1,104)};
\addplot[fRed, opacity=.45, line width=.35pt, forget plot] coordinates {(-3.5,-2) (-3.5,104)};
\addplot[fRed, opacity=.45, line width=.35pt, forget plot] coordinates {(-3.3,-2) (-3.3,104)};
\addplot[fill=fGreen, fill opacity=0.1, draw=none, forget plot] coordinates {(-5,92.817) (-4.5,97.856) (-4,100.22) (-3.5,100.54) (-3,100.73) (-2.5,100.28) (-2,99.765) (-1.5,99.479) (-1,84.426) (-0.5,45.683) (-0.5,30.027) (-1,67.921) (-1.5,91.43) (-2,98.323) (-2.5,99.072) (-3,95.801) (-3.5,89.908) (-4,81.222) (-4.5,77.363) (-5,75.141)} -- cycle;
\addplot[fGreen, line width=1.1pt, mark=*, mark size=.9pt] coordinates {(-5,83.979) (-4.5,87.609) (-4,90.723) (-3.5,95.222) (-3,98.268) (-2.5,99.676) (-2,99.044) (-1.5,95.455) (-1,76.173) (-0.5,37.855)};
\addplot[fGreen, only marks, mark=x, mark size=2.4pt, line width=1.1pt] coordinates {(-2.4,100) (-2.6,98.495) (-2.9,99.883) (-3.7,98.614) (-3.1,100)};
\addplot[fill=fOrange, fill opacity=0.1, draw=none, forget plot] coordinates {(-5,81.99) (-4.5,81.257) (-4,79.877) (-3.5,78.072) (-3,77.578) (-2.5,77.497) (-2,77.518) (-1.5,77.961) (-1,78.36) (-0.5,0.2728) (-0.5,-0.1042) (-1,60.557) (-1.5,76.68) (-2,76.395) (-2.5,76.409) (-3,76.278) (-3.5,75.271) (-4,71.78) (-4.5,70.925) (-5,69.395)} -- cycle;
\addplot[fOrange, line width=1.1pt, mark=*, mark size=.9pt] coordinates {(-5,75.692) (-4.5,76.091) (-4,75.828) (-3.5,76.671) (-3,76.928) (-2.5,76.953) (-2,76.956) (-1.5,77.321) (-1,69.459) (-0.5,0.084299)};
\addplot[fOrange, only marks, mark=x, mark size=2.4pt, line width=1.1pt] coordinates {(-3.5,74.492) (-3.1,76.459) (-3.1,77.508) (-3.5,78.367) (-3.3,76.459)};
\addplot[fill=fRed, fill opacity=0.1, draw=none, forget plot] coordinates {(-5,51.405) (-4.5,51.527) (-4,48.886) (-3.5,47.836) (-3,47.108) (-2.5,48.552) (-2,53.684) (-1.5,68.529) (-1,70.058) (-0.5,6.6538) (-0.5,4.4288) (-1,25.752) (-1.5,46.702) (-2,42.317) (-2.5,38.13) (-3,36.1) (-3.5,32.934) (-4,29.43) (-4.5,28.914) (-5,32.678)} -- cycle;
\addplot[fRed, line width=1.1pt, mark=*, mark size=.9pt] coordinates {(-5,42.041) (-4.5,40.221) (-4,39.158) (-3.5,40.385) (-3,41.604) (-2.5,43.341) (-2,48.001) (-1.5,57.615) (-1,47.905) (-0.5,5.5413)};
\addplot[fRed, only marks, mark=x, mark size=2.4pt, line width=1.1pt] coordinates {(-3.5,35.772) (-3.1,36.419) (-3.1,40.831) (-3.5,52.143) (-3.3,40.845)};
\end{axis}
\begin{axis}[at={(0,0)}, anchor=north west, width=.42\linewidth, height=.16\linewidth, scale only axis, xmin=-5.05, xmax=-0.45, axis x line=none, axis y line*=right, axis line style={black!45, line width=.5pt}, tick style={black!45, line width=.5pt}, tick align=outside,
 major tick length=2pt, ymode=log, ymin=0.02646, ymax=0.6464, ytick={0.03,0.1,0.3}, yticklabels={0.03,0.1,0.3}, ylabel={$R+|\partial_t\hat B|$}, ylabel shift=-3pt, clip=true]
\addplot[fGreen, line width=.9pt, dashed, forget plot] coordinates {(-5,0.043266) (-4.9,0.040533) (-4.8,0.039419) (-4.7,0.038681) (-4.6,0.037529) (-4.5,0.036359) (-4.4,0.035584) (-4.3,0.035187) (-4.2,0.034425) (-4.1,0.03377) (-4,0.033113) (-3.9,0.0332) (-3.8,0.032276) (-3.7,0.031804) (-3.6,0.031609) (-3.5,0.031218) (-3.4,0.031482) (-3.3,0.031555) (-3.2,0.031091) (-3.1,0.031183) (-3,0.030975) (-2.9,0.031445) (-2.8,0.031255) (-2.7,0.031828) (-2.6,0.031668) (-2.5,0.032007) (-2.4,0.032118) (-2.3,0.033097) (-2.2,0.033762) (-2.1,0.034237) (-2,0.034968) (-1.9,0.03574) (-1.8,0.037241) (-1.7,0.038607) (-1.6,0.039228) (-1.5,0.040487) (-1.4,0.041591) (-1.3,0.044152) (-1.2,0.046552) (-1.1,0.049385) (-1,0.058219) (-0.9,0.069108) (-0.8,0.09009) (-0.7,0.12612) (-0.6,0.18571) (-0.5,0.30189) (-0.4,0.37017) (-0.3,0.46087) (-0.2,0.5238) (-0.1,0.56208)};
\addplot[fOrange, line width=.9pt, dashed, forget plot] coordinates {(-5,0.04598) (-4.9,0.042144) (-4.8,0.040391) (-4.7,0.03919) (-4.6,0.038213) (-4.5,0.036901) (-4.4,0.036725) (-4.3,0.035362) (-4.2,0.03515) (-4.1,0.034411) (-4,0.033621) (-3.9,0.03309) (-3.8,0.032377) (-3.7,0.032266) (-3.6,0.03177) (-3.5,0.030897) (-3.4,0.031242) (-3.3,0.030433) (-3.2,0.030988) (-3.1,0.030989) (-3,0.031204) (-2.9,0.031416) (-2.8,0.032324) (-2.7,0.032781) (-2.6,0.032968) (-2.5,0.03357) (-2.4,0.0341) (-2.3,0.035464) (-2.2,0.035756) (-2.1,0.035735) (-2,0.036272) (-1.9,0.03725) (-1.8,0.038891) (-1.7,0.040203) (-1.6,0.041231) (-1.5,0.043448) (-1.4,0.045156) (-1.3,0.048505) (-1.2,0.053233) (-1.1,0.058206) (-1,0.070047) (-0.9,0.081733) (-0.8,0.10734) (-0.7,0.14523) (-0.6,0.20151) (-0.5,0.30948) (-0.4,0.36027) (-0.3,0.43774) (-0.2,0.50763) (-0.1,0.56096)};
\end{axis}
\begin{axis}[at={(current bounding box.south)}, anchor=north, yshift=-2pt, hide axis, width=1pt, height=1pt, scale only axis, xmin=0, xmax=1, ymin=0, ymax=1,
 legend columns=2, legend style={at={(0.5,0)}, anchor=north, draw=none, fill=none, font=\scriptsize, /tikz/every even column/.append style={column sep=10pt}}, legend cell align=left]
\addlegendimage{fGreen, line width=1.3pt} \addlegendentry{CBVF, $\gamma=0.2$, $k=0.2$}
\addlegendimage{fOrange, line width=1.3pt} \addlegendentry{avoid, $\gamma=0$, $k=0$}
\addlegendimage{fRed, line width=1.3pt} \addlegendentry{avoid, $\gamma=0$, $k=0.2$}
\addlegendimage{fInk, line width=.9pt, dashed} \addlegendentry{$R+|\partial_t\hat B|$ (right axis)}
\end{axis}
\end{tikzpicture}
\endgroup

%% file: 02_fig/clock_rules/tikz/clock_rules.tex
\begingroup
\definecolor{fRed}{HTML}{B22222}\definecolor{fOrange}{HTML}{E08A00}\definecolor{fGreen}{HTML}{2E8B57}\definecolor{fInk}{HTML}{3A3A3A}\definecolor{fBlue}{HTML}{2375A8}\definecolor{fGray}{HTML}{8A8A8A}
\begin{tikzpicture}[font=\scriptsize]
\begin{axis}[name=p0, at={(0,0)}, anchor=north west, width=.25\linewidth, height=.17\linewidth, scale only axis, xmin=-5.1, xmax=-0.4, axis lines=left, axis line style={black!45, line width=.5pt}, tick style={black!45, line width=.5pt}, tick align=outside, major tick length=2pt, ylabel shift=-3pt, ymajorgrids, grid style={black!10, line width=.4pt}, clip=true, ymin=-2, ymax=104, ytick={0,20,40,60,80,100}, xtick={-5,-4,-3,-2,-1}, xlabel={evaluation time $t_f$}, ylabel={kept safe [\%]},
 title={(a) Multi-Dubins}, title style={font=\scriptsize, at={(0,1)}, anchor=south west, inner xsep=0pt, align=left}]
\addplot[fGray, opacity=.5, line width=.4pt, forget plot] coordinates {(-5,-2) (-5,104)};
\addplot[fBlue, opacity=.5, line width=.4pt, forget plot] coordinates {(-3.9,-2) (-3.9,104)};
\addplot[fOrange, opacity=.5, line width=.4pt, forget plot] coordinates {(-2.9,-2) (-2.9,104)};
\addplot[fRed, opacity=.5, line width=.4pt, forget plot] coordinates {(-3,-2) (-3,104)};
\addplot[fGreen, line width=1.1pt, solid, mark=*, mark size=.7pt] coordinates {(-5,38.525) (-4.5,43.578) (-4,44.192) (-3.9,43.287) (-3.5,44.227) (-3,42.254) (-2.9,41.651) (-2.5,39.374) (-2,33.962) (-1.5,21.37) (-1,7.6552) (-0.5,2.7778)};
\addplot[fGray, only marks, mark=square*, mark size=2.1pt, line width=.9pt] coordinates {(-5,38.52)};
\addplot[fBlue, only marks, mark=triangle*, mark size=2.1pt, line width=.9pt] coordinates {(-3.9,43.29)};
\addplot[fOrange, only marks, mark=diamond*, mark size=2.1pt, line width=.9pt] coordinates {(-2.9,41.65)};
\addplot[fRed, only marks, mark=x, mark size=2.1pt, line width=.9pt] coordinates {(-3,42.25)};
\addplot[fGreen, line width=1.1pt, densely dotted, mark=*, mark size=.7pt] coordinates {(-5,87.363) (-4.5,88.433) (-4,90.387) (-3.9,90.047) (-3.5,93.085) (-3,92.695) (-2.9,93.246) (-2.5,92.414) (-2,94.454) (-1.5,94.192) (-1,91.756) (-0.5,89.209)};
\addplot[fGray, only marks, mark=square*, mark size=2.1pt, line width=.9pt] coordinates {(-5,87.36)};
\addplot[fBlue, only marks, mark=triangle*, mark size=2.1pt, line width=.9pt] coordinates {(-3.9,90.05)};
\addplot[fOrange, only marks, mark=diamond*, mark size=2.1pt, line width=.9pt] coordinates {(-2.9,93.25)};
\addplot[fRed, only marks, mark=x, mark size=2.1pt, line width=.9pt] coordinates {(-3,92.7)};
\end{axis}
\begin{axis}[at={(0,0)}, anchor=north west, width=.25\linewidth, height=.17\linewidth, scale only axis, xmin=-5.1, xmax=-0.4, axis x line=none, axis y line*=right, axis line style={black!45, line width=.5pt}, tick style={black!45, line width=.5pt}, tick align=outside,
 major tick length=0pt, ymode=log, ymin=0.06137, ymax=0.3458, ytick=\empty, clip=true]
\addplot[fInk, line width=.8pt, dashed] coordinates {(-5,0.096333) (-4.9,0.093462) (-4.8,0.091274) (-4.7,0.089586) (-4.6,0.087661) (-4.5,0.085933) (-4.4,0.083541) (-4.3,0.081458) (-4.2,0.079575) (-4.1,0.077973) (-4,0.076404) (-3.9,0.075127) (-3.8,0.074376) (-3.7,0.073427) (-3.6,0.072502) (-3.5,0.071808) (-3.4,0.07111) (-3.3,0.070674) (-3.2,0.070626) (-3.1,0.070763) (-3,0.070579) (-2.9,0.070583) (-2.8,0.070976) (-2.7,0.071542) (-2.6,0.072365) (-2.5,0.07343) (-2.4,0.074801) (-2.3,0.076375) (-2.2,0.078973) (-2.1,0.081716) (-2,0.085063) (-1.9,0.089218) (-1.8,0.094158) (-1.7,0.1001) (-1.6,0.10709) (-1.5,0.11501) (-1.4,0.12407) (-1.3,0.13531) (-1.2,0.14807) (-1.1,0.16346) (-1,0.18038) (-0.9,0.19912) (-0.8,0.21785) (-0.7,0.23548) (-0.6,0.25206) (-0.5,0.26648) (-0.4,0.27814) (-0.3,0.28849) (-0.2,0.2959) (-0.1,0.30067)};
\end{axis}
\begin{axis}[name=p1, at={(p0.north east)}, xshift=.045\linewidth, anchor=north west, width=.25\linewidth, height=.17\linewidth, scale only axis, xmin=-5.1, xmax=-0.4, axis lines=left, axis line style={black!45, line width=.5pt}, tick style={black!45, line width=.5pt}, tick align=outside, major tick length=2pt, ylabel shift=-3pt, ymajorgrids, grid style={black!10, line width=.4pt}, clip=true, ymin=-2, ymax=104, ytick={0,20,40,60,80,100}, xtick={-5,-4,-3,-2,-1}, xlabel={evaluation time $t_f$},
 title={(b) Quadrotor}, title style={font=\scriptsize, at={(0,1)}, anchor=south west, inner xsep=0pt, align=left}]
\addplot[fGray, opacity=.5, line width=.4pt, forget plot] coordinates {(-5,-2) (-5,104)};
\addplot[fBlue, opacity=.5, line width=.4pt, forget plot] coordinates {(-3,-2) (-3,104)};
\addplot[fOrange, opacity=.5, line width=.4pt, forget plot] coordinates {(-4,-2) (-4,104)};
\addplot[fRed, opacity=.5, line width=.4pt, forget plot] coordinates {(-3.2,-2) (-3.2,104)};
\addplot[fGreen, line width=1.1pt, solid, mark=*, mark size=.7pt] coordinates {(-5,67.308) (-4.5,72.727) (-4,78.182) (-3.5,72.727) (-3.2,67.857) (-3,69.091) (-2.5,61.818) (-2,52.727) (-1.5,42.857) (-1,27.273) (-0.5,8.75)};
\addplot[fGray, only marks, mark=square*, mark size=2.1pt, line width=.9pt] coordinates {(-5,67.31)};
\addplot[fBlue, only marks, mark=triangle*, mark size=2.1pt, line width=.9pt] coordinates {(-3,69.09)};
\addplot[fOrange, only marks, mark=diamond*, mark size=2.1pt, line width=.9pt] coordinates {(-4,78.18)};
\addplot[fRed, only marks, mark=x, mark size=2.1pt, line width=.9pt] coordinates {(-3.2,67.86)};
\addplot[fGreen, line width=1.1pt, densely dotted, mark=*, mark size=.7pt] coordinates {(-5,100) (-4.5,100) (-4,100) (-3.5,100) (-3.2,100) (-3,100) (-2.5,100) (-2,100) (-1.5,98.214) (-1,74.242) (-0.5,53.75)};
\addplot[fGray, only marks, mark=square*, mark size=2.1pt, line width=.9pt] coordinates {(-5,100)};
\addplot[fBlue, only marks, mark=triangle*, mark size=2.1pt, line width=.9pt] coordinates {(-3,100)};
\addplot[fOrange, only marks, mark=diamond*, mark size=2.1pt, line width=.9pt] coordinates {(-4,100)};
\addplot[fRed, only marks, mark=x, mark size=2.1pt, line width=.9pt] coordinates {(-3.2,100)};
\end{axis}
\begin{axis}[at={(p0.north east)}, xshift=.045\linewidth, anchor=north west, width=.25\linewidth, height=.17\linewidth, scale only axis, xmin=-5.1, xmax=-0.4, axis x line=none, axis y line*=right, axis line style={black!45, line width=.5pt}, tick style={black!45, line width=.5pt}, tick align=outside,
 major tick length=0pt, ymode=log, ymin=0.04239, ymax=0.7882, ytick=\empty, clip=true]
\addplot[fInk, line width=.8pt, dashed] coordinates {(-5,0.065939) (-4.9,0.062035) (-4.8,0.062815) (-4.7,0.058033) (-4.6,0.057316) (-4.5,0.057821) (-4.4,0.055966) (-4.3,0.052994) (-4.2,0.051325) (-4.1,0.051303) (-4,0.049029) (-3.9,0.049832) (-3.8,0.051181) (-3.7,0.051432) (-3.6,0.051712) (-3.5,0.053127) (-3.4,0.051005) (-3.3,0.049037) (-3.2,0.048748) (-3.1,0.049838) (-3,0.049766) (-2.9,0.051741) (-2.8,0.055895) (-2.7,0.056887) (-2.6,0.060619) (-2.5,0.06511) (-2.4,0.068585) (-2.3,0.072415) (-2.2,0.074761) (-2.1,0.079521) (-2,0.081664) (-1.9,0.085885) (-1.8,0.092175) (-1.7,0.10254) (-1.6,0.11527) (-1.5,0.12923) (-1.4,0.15068) (-1.3,0.16932) (-1.2,0.19141) (-1.1,0.21534) (-1,0.24194) (-0.9,0.27445) (-0.8,0.31275) (-0.7,0.3604) (-0.6,0.41382) (-0.5,0.49848) (-0.4,0.60996) (-0.3,0.68539) (-0.2,0.65917) (-0.1,0.56286)};
\end{axis}
\begin{axis}[name=p2, at={(p1.north east)}, xshift=.045\linewidth, anchor=north west, width=.25\linewidth, height=.17\linewidth, scale only axis, xmin=-5.1, xmax=-0.4, axis lines=left, axis line style={black!45, line width=.5pt}, tick style={black!45, line width=.5pt}, tick align=outside, major tick length=2pt, ylabel shift=-3pt, ymajorgrids, grid style={black!10, line width=.4pt}, clip=true, ymin=-2, ymax=104, ytick={0,20,40,60,80,100}, xtick={-5,-4,-3,-2,-1}, xlabel={evaluation time $t_f$},
 title={(c) F16}, title style={font=\scriptsize, at={(0,1)}, anchor=south west, inner xsep=0pt, align=left}]
\addplot[fGray, opacity=.5, line width=.4pt, forget plot] coordinates {(-5,-2) (-5,104)};
\addplot[fBlue, opacity=.5, line width=.4pt, forget plot] coordinates {(-3.2,-2) (-3.2,104)};
\addplot[fOrange, opacity=.5, line width=.4pt, forget plot] coordinates {(-3.8,-2) (-3.8,104)};
\addplot[fRed, opacity=.5, line width=.4pt, forget plot] coordinates {(-3.2,-2) (-3.2,104)};
\addplot[fGreen, line width=1.1pt, solid, mark=*, mark size=.7pt] coordinates {(-5,86.556) (-4.5,73.075) (-4,72.27) (-3.8,78.119) (-3.5,88.229) (-3.2,88.386) (-3,83.099) (-2.5,51.005) (-2,67.169) (-1.5,87.124) (-1,31.75) (-0.5,0.05)};
\addplot[fGray, only marks, mark=square*, mark size=2.1pt, line width=.9pt] coordinates {(-5,86.56)};
\addplot[fBlue, only marks, mark=triangle*, mark size=2.1pt, line width=.9pt] coordinates {(-3.2,88.39)};
\addplot[fOrange, only marks, mark=diamond*, mark size=2.1pt, line width=.9pt] coordinates {(-3.8,78.12)};
\addplot[fRed, only marks, mark=x, mark size=2.1pt, line width=.9pt] coordinates {(-3.2,88.39)};
\addplot[fGreen, line width=1.1pt, densely dotted, mark=*, mark size=.7pt] coordinates {(-5,96.828) (-4.5,87.62) (-4,87.066) (-3.8,90.845) (-3.5,97.988) (-3.2,98.894) (-3,95.02) (-2.5,71.457) (-2,93.524) (-1.5,99.299) (-1,85.25) (-0.5,15.85)};
\addplot[fGray, only marks, mark=square*, mark size=2.1pt, line width=.9pt] coordinates {(-5,96.83)};
\addplot[fBlue, only marks, mark=triangle*, mark size=2.1pt, line width=.9pt] coordinates {(-3.2,98.89)};
\addplot[fOrange, only marks, mark=diamond*, mark size=2.1pt, line width=.9pt] coordinates {(-3.8,90.85)};
\addplot[fRed, only marks, mark=x, mark size=2.1pt, line width=.9pt] coordinates {(-3.2,98.89)};
\end{axis}
\begin{axis}[at={(p1.north east)}, xshift=.045\linewidth, anchor=north west, width=.25\linewidth, height=.17\linewidth, scale only axis, xmin=-5.1, xmax=-0.4, axis x line=none, axis y line*=right, axis line style={black!45, line width=.5pt}, tick style={black!45, line width=.5pt}, tick align=outside,
 major tick length=0pt, ymode=log, ymin=0.5001, ymax=6.06, ytick=\empty, clip=true]
\addplot[fInk, line width=.8pt, dashed] coordinates {(-5,0.81754) (-4.9,0.87784) (-4.8,0.8452) (-4.7,0.78453) (-4.6,0.80039) (-4.5,0.72694) (-4.4,0.80103) (-4.3,0.80678) (-4.2,0.71592) (-4.1,0.75766) (-4,0.73869) (-3.9,0.75106) (-3.8,0.71454) (-3.7,0.64923) (-3.6,0.67988) (-3.5,0.69316) (-3.4,0.61189) (-3.3,0.63321) (-3.2,0.57507) (-3.1,0.6107) (-3,0.64604) (-2.9,0.69688) (-2.8,0.75078) (-2.7,0.78531) (-2.6,0.86501) (-2.5,0.96549) (-2.4,0.86513) (-2.3,0.78478) (-2.2,0.86882) (-2.1,0.94994) (-2,1.0488) (-1.9,0.97156) (-1.8,1.0049) (-1.7,1.2735) (-1.6,1.3006) (-1.5,1.374) (-1.4,1.5763) (-1.3,1.5796) (-1.2,1.7068) (-1.1,1.7228) (-1,1.9244) (-0.9,1.9536) (-0.8,2.163) (-0.7,2.3573) (-0.6,2.5601) (-0.5,2.7367) (-0.4,3.298) (-0.3,4.5613) (-0.2,5.2695) (-0.1,4.1594)};
\end{axis}
\begin{axis}[at={(current bounding box.south)}, anchor=north, yshift=-2pt, hide axis, width=1pt, height=1pt, scale only axis, xmin=0, xmax=1, ymin=0, ymax=1,
 legend columns=4, legend style={at={(0.5,0)}, anchor=north, draw=none, fill=none, font=\scriptsize, /tikz/every even column/.append style={column sep=8pt}}, legend cell align=left]
\addlegendimage{fGreen, line width=1.2pt} \addlegendentry{nominal fallback}
\addlegendimage{fGreen, line width=1.2pt, densely dotted} \addlegendentry{maximizing fallback}
\addlegendimage{fInk, line width=.8pt, dashed} \addlegendentry{$R+|\partial_t\hat B|$ (right axis, log scale)}
\addlegendimage{only marks, mark=square*, fGray} \addlegendentry{default $t_f=-5$}
\addlegendimage{only marks, mark=triangle*, fBlue} \addlegendentry{$\tsig$}
\addlegendimage{only marks, mark=diamond*, fOrange} \addlegendentry{$\tpart$}
\addlegendimage{only marks, mark=x, fRed, line width=.9pt} \addlegendentry{$\tst$}
\end{axis}
\end{tikzpicture}
\endgroup

%% file: 01_tex/09_Appendix_SAC.tex
\section{SAC Learner}\label{app:sac}
For a transition to $\state'=\flow_\delta(\state,\ctrl)$ and $\ctrl'\sim\policy_\vartheta(\cdot\mid \state',\tvar+\stepsize)$, the critics regress on
\begin{equation}
    \target=\min\Big\{\margin_p(\state),\;\max\Big\{-1,\;e^{\gamma\delta}\min_{i=1,2}\critic_{\bar\varphi_i}(\state',\tvar+\stepsize,\ctrl')-\entcoef \entweight\log\policy_\vartheta(\ctrl'\mid \state',\tvar+\stepsize)\Big\}\Big\},
    \label{eq:sac_target}
\end{equation}
with target networks $\critic_{\bar\varphi_i}$, entropy weight $\entweight=(e^{\gamma\delta}-1)/\decay$ ($\entweight=\stepsize$ for $\decay=0$), temperature $\entcoef$ and terminal target $\margin_p$. The lower clipping at $-1$ only bounds the regression targets, which would otherwise grow like $-e^{\decay\horizon}$ on unrecoverable states. Without the entropy term, it does not change the value where it matters: by induction over the time steps, the clipped recursion agrees with \eqref{eq:backup} wherever $\Bval_\delta\ge-1$ and is at most $-1$ elsewhere. If $e^{\decay\delta}\max_{\ctrl}\Bval_\delta(\flow_\delta(\state,\ctrl),\tvar+\delta)\ge-1$, the clipping is inactive; otherwise both values are at most $-1$. Hence all superlevel sets $\{\Bval_\delta\ge c\}$ with $c>-1$, and the gradients in their interior, are unchanged; this includes every level used by Proposition~\ref{prop:slack}, since $-\slack/\decay\ge-\pad>-1$. Like \eqref{eq:backup}, the target evaluates the margin only at the sampling instants. Between them, the margin along a trajectory deviates from its sampled value by at most $L_l M\delta$, where $L_l$ is a Lipschitz constant of $\margin_p$ and $M$ bounds $\|\dyn\|$ on $\domain$. Proposition~\ref{prop:slack} does not use \eqref{eq:backup} itself: a dip of the margin between sampling instants appears as a violation of the continuous-time barrier condition, i.e., in the residual $\resid_\gamma$ that \eqref{eq:sigma} bounds by $\slack$. Finally, the uniqueness of $\Bval_\delta$ makes the learning target well defined, but it does not imply that the learned critics converge to it; we treat the learned value as an approximation whose errors enter Proposition~\ref{prop:slack} through $\slack$ and $\marginerr$. The actor minimizes $\mathbb E_{\ctrl\sim\policy_\vartheta}[\entcoef \entweight\log\policy_\vartheta(\ctrl\mid \state,\tvar)-\min_i\critic_{\varphi_i}(\state,\tvar,\ctrl)]$. Networks have $3\times256$ softplus units and $\horizon=5$\,s. With probability one half, training states are drawn from the band $-\pad\le \margin_p(\state)\le0.15$, otherwise from the benchmark's proposal distribution, whose states below $-\pad$ are kept with probability $0.25$; the time is drawn uniformly from $[-\horizon,0]$. Exceptions: the Dubins car uses the band $0\le\margin_p\le0.15$, and F16 uses the setting of footnote~\ref{fn:f16}.

%% file: 01_tex/07_Appendix_Models.tex
\section{Benchmark Models, Training and Test Protocols}\label{app:models}

\begin{figure}[ht]
\centering
\includegraphics[width=\linewidth]{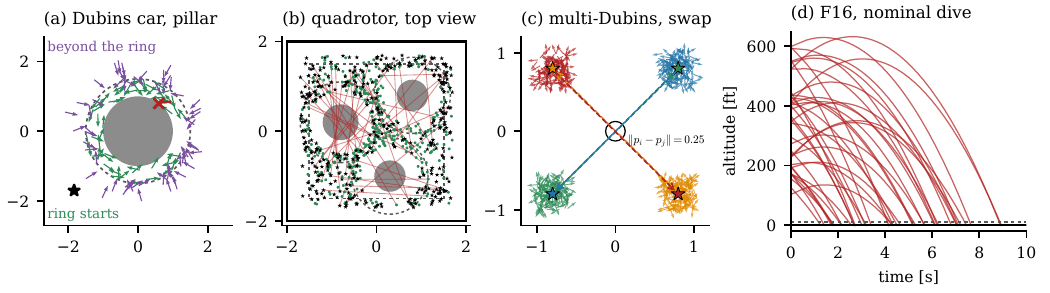}
\caption{Test scenarios. (a)~Dubins car: obstacle (gray), padding ring (dashed), starts in the ring (green) and beyond it (purple) with their headings; red: one colliding nominal run. (b)~Quadrotor, top view: pillars with padding (dashed), the 362 starts (green) and goals (stars) of the \gls{mpc} test. (c)~Multi-Dubins swap test: colliding starts of the four cars, goals on the opposite corners (stars). (d)~F16: altitude of 40 dive starts under the nominal dive command.}
\label{fig:scenarios}
\end{figure}

Fig.~\ref{fig:scenarios} shows the test scenarios. All systems use normalized inputs $\ctrl\in[-1,1]^m$; physical safety is assessed with the unpadded margin $\margin$, and the evaluation time $\tvar_f$ is fixed during deployment.

\subsection{Quadrotor in a Three-Pillar Room}
Rigid body in normalized units with state $(\pos,\vel,\roll,\pitch,\yaw,\bodyrate)\in\mathbb R^{12}$, thrust $1+\ctrl_0\in[0,2]$ and body torques $\ctrl_{1:3}$: $\dot\pos=\vel$, $\dot\vel=(1+\ctrl_0)\rotmat(\roll,\pitch,\yaw)\unitvec_3-\unitvec_3$, ZYX Euler kinematics and $\dot\bodyrate=\ctrl_{1:3}$. The room $|\pos_x|,|\pos_y|\le2$, $0\le\pos_z\le3$ contains three pillars of radius 0.35--0.4. The margin is the minimum of the obstacle distance $\dist(\pos)$ and the tilt limits $1-|\roll|$, $1-|\pitch|$; the obstacles are padded by $\pad=0.5$, the tilt limits by 0.1. Training proposals are normal about the center of the room with velocities, angles and rates in a bounded box. \emph{\gls{mpc} test}: an obstacle-blind receding-horizon \gls{ilqr} steers from random starts ($\margin(\state_0)\ge0.3$) to random goals; we keep the 362 of 2000 start--goal pairs in which it reaches the goal but violates $\margin\ge0$ on the way, and simulate the filtered runs for 15\,s (\gls{rk4}, step 0.002); ``at goal'' means within 0.25 of the goal.

\subsection{F16 Ground-Collision Avoidance}
We use the F16 GCAS benchmark of \citet{so.2024} as implemented there ($\state\in\mathbb R^{16}$, three autopilot commands, constraints on altitude, angle of attack, sideslip, pitch and an integrator, scaled and clipped to $[-1,1]$), with padding $\pad=0.1$ (10\,ft of altitude) and the training of footnote~\ref{fn:f16}. \emph{Dive test}: 2000 near-level starts at 100--600\,ft with $\margin(\state_0)\ge0.3$ under a sustained dive command, \gls{rk4} with step 0.001 for 10\,s.

\subsection{Multi-Dubins Collision Avoidance}
Four Dubins cars as in \citet{bansal.2021}, all controlled: $\dot \posx_i=0.6\cos\heading_i$, $\dot \posy_i=0.6\sin\heading_i$, $\dot\heading_i=1.1\,\ctrl_i$; $\margin(\state)=\min_{i<j}\|\pos_i-\pos_j\|-0.25$ with padding $\pad=0.5$. Training proposals are uniform on $[-1.1,1.1]^2$ with uniform headings. \emph{Swap test}: each car starts near one corner of $0.8\,(\pm1,\pm1)$ and steers straight at the opposite corner, ignoring the others; 1872 of 2000 starts collide without filter; filtered runs last 15\,s (\gls{rk4}, step 0.001).

%% file: 01_tex/08_Appendix_Results.tex
\section{Additional Results}\label{app:results}

\subsection{Dubins Car}
\label{app:dubins_pillar}
The car follows $\dot \posx=\cos\heading$, $\dot \posy=\sin\heading$, $\dot\heading=\ctrl$, $|\ctrl|\le1$, around an obstacle of radius 1 with padding $\pad=0.5$. The exact values are computed on a $181\times181\times72$ grid with hj\_reachability over 12\,s (converged); the learned values use 50 training calls with the band $0\le\margin_p\le0.15$ and five seeds per rate. The test starts are 1000 states of the padding ring outside the padded and inside the physical viability kernel whose unfiltered run collides; the nominal controller steers at a goal behind the obstacle, and runs last 15\,s (\gls{rk4}, step 0.01\,s). Proposition~\ref{prop:slack} covers starts with $\hval(\state_0)\ge-\pad$: all starts for the exact avoid value, 904 for the exact \gls{cbvf} (whose weighting $e^{\decay(\stime-\tvar)}\ge1$ makes some viable starts more negative), and 852--872 (\gls{cbvf}) and 980--994 (avoid) per seed for the learned values. With the exact values, both matched filters keep all covered starts safe without slack; with slack $\slack=0.05$ and $0.1$, the exact \gls{cbvf} still keeps all of them safe, whereas the exact avoid value keeps only $78.5\%$ and $55.8\%$, since the slack lets its value decrease.

\paragraph{Starts beyond the padding ring.} Zone-A starts beyond the ring make up about half of all colliding zone-A starts. They give the same ordering (Table~\ref{tab:dubins_outer}), but the \gls{cbvf} saturates lower ($92\%$ at $\slack=0.05$). The missing starts head almost exactly at the obstacle center, where turning left and right are equally good and the value is not differentiable in the heading: the gradient underestimates the effect of steering, the \gls{qp} appears infeasible, and the nominal fallback steers into the obstacle. This is not caused by learning: the exact \gls{cbvf} keeps only $15\%$ of these starts safe with the nominal fallback, but $99\%$ with the maximizing one.

\begin{table}[ht]
\centering
\caption{Dubins car: starts kept safe by the learned filters [\%] at $\tst$ (nominal fallback, starts with $\hlearn(\state_0)\ge-\pad$, mean over five seeds) over the slack, for starts in the padding ring (Fig.~\ref{fig:dubins_sigma}(a)) and beyond it.}
\label{tab:dubins_outer}
\small
\begin{tabular}{llcccccc}
\toprule
 & starts & $\slack=0$ & $0.02$ & $0.05$ & $0.1$ & $0.15$ & $0.2$ \\
\midrule
\gls{cbvf}, $\decay=\frate=0.2$ & ring & 14.8 & 63.0 & 99.4 & 100 & 79.0 & 26.3 \\
 & beyond & 11.3 & 54.3 & 92.2 & 94.1 & 81.0 & 30.6 \\
avoid, $\decay=\frate=0$ & ring & 52.5 & 75.0 & 76.7 & 52.1 & 16.9 & 0.9 \\
 & beyond & 42.5 & 72.8 & 81.0 & 61.5 & 22.5 & 1.3 \\
avoid, $\decay=0$, $\frate=0.2$ & ring & 6.5 & 18.3 & 41.2 & 76.7 & 72.6 & 24.7 \\
 & beyond & 3.0 & 12.6 & 43.7 & 77.2 & 78.4 & 30.4 \\
\bottomrule
\end{tabular}
\end{table}

\subsection{Higher-Dimensional Benchmarks}
\label{app:benchmarks}
The time-dependent certificates share $\horizon=5$\,s, $\decay=0.2$ (except the avoid-value ablation) and $3\times256$ networks; the \gls{pinn}-based learner uses sine activations, and \gls{pncbf} and \gls{ncbf} keep the settings of their implementations except for the padding. Table~\ref{tab:std2_full} extends Table~\ref{tab:std2} by goal reaching and \gls{qp} feasibility.

\begin{table}[ht]
\centering
\caption{Results without slack ($\slack=0$) for all certificates (one seed, $\frate=0.2$, evaluation time $\tst$ in the convention $\tvar_f\in[-5,0]$); Table~\ref{tab:std2} reports our certificate and the avoid-value ablation with $\slack=\decay\pad/2$ (quadrotor and F16: $\slack=\decay\pad_{\min}=0.02$). Each entry: nominal / maximizing fallback. Kept safe: share of the certified starts that stay physically safe over 15\,s (F16: 10\,s); safe of all: the same starts as a share of all test starts (1872, 362 and 2000), which accounts for the different certified sets; \ldots\ and at goal: additionally every vehicle reaches its goal (multi-Dubins) or the goal region (quadrotor) within 15\,s; \gls{qp} feasible: share of feasible filter steps along the certified runs. n.e.: not evaluated; --: not applicable.}
\label{tab:std2_full}
\footnotesize
\resizebox{\linewidth}{!}{%
\begin{tabular}{llcrcccc}
\toprule
Benchmark & Certificate & $\tst$ & Certified & Kept safe [\%] & Safe of all [\%] & \ldots\ and at goal [\%] & \gls{qp} feasible [\%] \\
\midrule
Multi-Dubins ($\pad=0.5$) & \gls{sac}-\gls{cbvf} (ours) & $-3.0$ & 1588 & 42.7 / 95.5 & 36.2 / 81.0 & 22.2 / 28.8 & 84.1 / 88.3 \\
 & \gls{sac}, avoid value & $-3.0$ & 1853 & 21.7 / 87.7 & 21.5 / 86.8 & 13.0 / 17.5 & 80.3 / 86.0 \\
 & \gls{dqn}-\gls{cbvf} & $-3.7$ & 1870 & 4.3 / 81.4 & 4.3 / 81.3 & 2.9 / 19.9 & 66.2 / 69.5 \\
 & \gls{pinn}-based & $-3.4$ & 1872 & 25.4 / 31.6 & 25.4 / 31.6 & 5.8 / 6.8 & 80.6 / 62.6 \\
 & \gls{pncbf} & -- & 1419 & 19.2 / 74.5 & 14.5 / 56.5 & 10.2 / 13.1 & 79.1 / 85.3 \\
 & \gls{ncbf} & -- & 0 & -- & -- & -- & -- \\
\midrule
Quadrotor ($\pad=0.5$, tilt 0.1) & \gls{sac}-\gls{cbvf} (ours) & $-3.2$ & 56 & 69.6 / 100 & 10.8 / 15.5 & 53.6 / 8.9 & 83.1 / 71.8 \\
 & \gls{sac}, avoid value & $-3.8$ & 48 & 58.3 / 100 & 7.7 / 13.3 & 52.1 / 22.9 & 82.6 / 72.3 \\
 & \gls{dqn}-\gls{cbvf} & $-1.9$ & 66 & 50.0 / 42.4 & 9.1 / 7.7 & 37.9 / 12.1 & 78.2 / 52.2 \\
 & \gls{pinn}-based & $-2.3$ & 108 & 0.9 / 0.0 & 0.3 / 0.0 & 0.0 / 0.0 & 60.4 / 23.9 \\
 & \gls{pncbf} & -- & 49 & 30.6 / 83.7 & 4.1 / 11.3 & 18.4 / 16.3 & 83.4 / 64.0 \\
 & \gls{ncbf} & -- & 18 & 0.0 / 0.0 & 0.0 / 0.0 & 0.0 / 0.0 & 59.1 / 40.6 \\
\midrule
F16 (setting of footnote~\ref{fn:f16}) & \gls{sac}-\gls{cbvf} & $-3.2$ & 1989 & 86.7 / 99.4 & 86.2 / 98.8 & -- & n.e. \\
 & \gls{sac}, avoid value & $-3.3$ & 1991 & 17.6 / 61.8 & 17.5 / 61.5 & -- & n.e. \\
 & \gls{dqn}-\gls{cbvf} & $-4.0$ & 1988 & 4.6 / 14.6 & 4.5 / 14.5 & -- & 57.0 / 76.8 \\
 & \gls{pinn}-based & $-3.8$ & 2000 & 0.1 / 0.1 & 0.1 / 0.1 & -- & 81.9 / 74.6 \\
 & \gls{pncbf} & -- & 1995 & -- / 99.9 & -- / 99.7 & -- & n.e. \\
 & \gls{ncbf} & -- & 2000 & 1.7 / 0.1 & 1.7 / 0.1 & -- & 45.5 / 41.4 \\
\bottomrule
\end{tabular}}
\end{table}